\documentclass{article}

\usepackage{arxiv}

\usepackage[utf8]{inputenc} 
\usepackage[T1]{fontenc}    
\usepackage{hyperref}       
\usepackage{url}            
\usepackage{booktabs}       
\usepackage{amsfonts}       
\usepackage{nicefrac}       
\usepackage{microtype}      
\usepackage{lipsum}		
\usepackage{graphicx}
\usepackage[super,sort&compress]{natbib}
\usepackage{doi}
\usepackage{amsmath,amssymb,mathtools}
\usepackage{caption, subcaption}
\usepackage{float}

\DeclareMathOperator{\logit}{logit}

\title{Bivariate Skew-Normal Random-effects Model for
Individual Participant Data Meta-analysis of Diagnostic Test
Accuracy Studies}

\author{ 
	\href{https://orcid.org/0000-0002-0171-588X}{\includegraphics[scale=0.06]{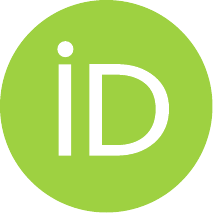}\hspace{1mm}Diribsa T. Bedada} \\
	Department of Statistics and Actuarial Science\\
	University of Waterloo\\
	Waterloo, Ontario, Canada \\
\And
\href{https://orcid.org/0000-0002-3154-3855}{\includegraphics[scale=0.06]{orcid.pdf}\hspace{1mm}Zelalem F. Negeri}\thanks{Corresponding author: Zelalem F. Negeri, Ph.D., Department of Statistics and Actuarial Science; University of Waterloo, M3 4116; Waterloo, Ontario, Canada N2L 3G1; Tel +1 519 888 4567, ext 4118; Email: znegeri@uwaterloo.ca.} \\
	Department of Statistics and Actuarial Science\\
	University of Waterloo\\
	Waterloo, Ontario, Canada
}

\renewcommand{\shorttitle}{Methods for Assessing Distributional Assumptions in IPDMA of DTAs}

\begin{document}
\maketitle

\begin{abstract}
One-stage individual participant data meta-analysis (IPDMA) of diagnostic test accuracy (DTA) studies allows direct modelling of participant-level information, but conventional approaches typically assume bivariate normal study-specific random effects. However, this assumption may be restrictive in the presence of asymmetric between-study heterogeneity. We propose a bivariate skew-normal generalized linear mixed model (BSNGLMM) that replaces the bivariate normal random-effects distribution with a centred bivariate skew-normal distribution.
The proposed parameterization accommodates asymmetry while preserving the interpretation of the pooled sensitivity, pooled specificity, and between-study variance-covariance parameters. Model parameters are estimated by maximum likelihood using the Laplace approximation implemented in Template Model Builder (TMB), with automatic differentiation used for efficient and accurate derivative calculations. Extensive simulation studies showed that the BSNGLMM performed comparably to the conventional bivariate generalized linear mixed model for estimating pooled sensitivity and specificity, while providing more accurate and precise estimation of the between-study variance-covariance parameters. Applications to a published DTA meta-analysis and a semi-synthetic IPD dataset illustrate the proposed methodology under contrasting patterns of between-study heterogeneity. Overall, the proposed BSNGLMM provides a flexible likelihood-based framework for one-stage IPDMA of DTA studies when the bivariate normal random-effects assumption may be inadequate.
\end{abstract}


\section{Introduction}
\label{sec:introduction}        

Diagnostic tests play a fundamental role throughout the clinical pathway,
including disease screening, diagnosis, prognosis, treatment selection, and disease monitoring. Reliable assessment of diagnostic accuracy is therefore essential for evidence-based clinical decision-making and healthcare policy. However, estimates of diagnostic performance often vary substantially across studies because of differences in patient populations, disease prevalence and spectrum, study design, diagnostic thresholds, reference standards, clinical settings, and methodological quality. Consequently, systematic reviews and meta-analyses have become indispensable for synthesizing evidence across studies, providing more precise and generalizable estimates of diagnostic accuracy while accounting for between-study heterogeneity \cite{deeks2001systematic, leeflang2014systematic,macaskill2010cochrane, deeks2023cochrane}.

Unlike intervention meta-analysis, diagnostic test accuracy (DTA)
meta-analysis requires the joint synthesis of two correlated outcome measures,
sensitivity and specificity. Because these measures are intrinsically linked
through the diagnostic threshold, separate analyses ignore their correlation,
underestimate uncertainty, and may lead to misleading conclusions regarding
overall diagnostic performance
\cite{reitsma2005bivariate, harbord2007unification}. These challenges
motivated the development of hierarchical random-effects models. Early DTA
meta-analyses relied on summary receiver operating characteristic (SROC)
regression models \cite{moses1993combining}, which were subsequently replaced
by the hierarchical SROC (HSROC) model
\cite{rutter2001hierarchical} and the bivariate random-effects model of
\citet{reitsma2005bivariate}. Under suitable parameterizations, the HSROC and
bivariate models are mathematically equivalent while providing complementary
interpretations of diagnostic performance
\cite{harbord2007unification}. The bivariate model is commonly formulated as
a generalized linear mixed model (GLMM)
\cite{chu2006bivariate, hamza2008binomial}, which has become the standard
framework for DTA meta-analysis because it jointly models sensitivity and
specificity, accounts for between-study heterogeneity through correlated
random effects, and employs exact binomial likelihoods to model within-study variation.

The increasing availability of individual participant data (IPD) has
stimulated growing interest in one-stage IPD
meta-analysis (IPDMA), in which participant-level observations from all
studies are analyzed simultaneously within a unified hierarchical framework.
Compared with conventional aggregate-data meta-analysis, one-stage IPDMA
preserves the multilevel structure of the data, allows direct incorporation of
participant-level covariates, facilitates investigation of effect modifiers
and interactions, reduces ecological bias, and provides greater modelling
flexibility and statistical efficiency
\cite{stewart1993meta, stewart2002ipd, riley2010meta,
debray2017guide}. These advantages are particularly important in DTA studies,
where participant characteristics such as age, sex, disease severity,
comorbidities, genetic factors, and biomarker levels may influence diagnostic
performance.

Most existing one-stage IPD models for DTA studies are direct extensions of
the conventional bivariate normal GLMM (BGLMM) and therefore inherit its assumption that the
study-specific random effects follow a multivariate normal distribution.
Although this assumption provides mathematical tractability and computational
efficiency, it may inadequately represent the complex between-study
heterogeneity encountered in practice. Differences in disease spectrum,
patient demographics, diagnostic thresholds, laboratory procedures, reference
standards, study quality, and clinical settings may produce asymmetric,
heavy-tailed, or otherwise non-normal random-effects distributions. Violation
of the multivariate normal assumption may consequently affect estimation of
between-study heterogeneity, prediction intervals, and statistical inference
for pooled sensitivity and specificity
\cite{deeks2001systematic, leeflang2014systematic,
deeks2023cochrane}.

These limitations have motivated the development of flexible random-effects
models in both the mixed-effects and meta-analysis literature. Proposed
approaches include finite mixture models \cite{verbeke1996linear},
heavy-tailed distributions \cite{pinheiro2001efficient},
flexible parametric random-effects distributions \cite{lee2008flexible},
beta-binomial models \cite{hamza2008binomial},
copula models \cite{kuss2014meta, nikoloulopoulos2015mixed},
and robust random-effects models \cite{negeri2020robust}. Collectively, these approaches demonstrate that relaxing
the multivariate normal assumption can improve statistical inference in the
presence of complex between-study heterogeneity.

Among these alternatives, the multivariate skew-normal family provides a
particularly attractive extension of the multivariate normal distribution by
explicitly accommodating asymmetric between-study heterogeneity while
preserving many of the attractive analytical and computational properties of
the normal family. Originally introduced by \citet{azzalini1985class} and
extended to the multivariate setting by \citet{azzalini1996multivariate}, the
skew-normal distribution has been widely applied in multivariate analysis,
mixed-effects modelling, and likelihood-based statistical inference
\cite{azzalini2013skew}. Building on this framework,
\citet{negeri2020skew} proposed a bivariate skew-normal random-effects model
for aggregate-data DTA meta-analysis, demonstrating improved performance when
the underlying random-effects distribution departs from normality.

Despite these methodological advances, flexible random-effects models for DTA
meta-analysis have remained largely confined to the aggregate-data setting.
Existing one-stage IPDMA models continue to assume multivariate normal random
effects and therefore cannot accommodate asymmetric between-study
heterogeneity. Extending skew-normal random-effects models to one-stage IPDMA
is considerably more challenging than simply replacing the normal
distribution. The multivariate skew-normal distribution is naturally
parameterized through location, scale, and shape parameters, implying that its
scale matrix no longer corresponds directly to the between-study
variance-covariance matrix. Consequently, an appropriate reparameterization is
required to preserve centred random effects, maintain the population-average
interpretation of the fixed-effect parameters, and retain an interpretable
representation of between-study heterogeneity.

To address these challenges, we propose a Bivariate Skew-Normal
Generalized Linear Mixed Model (BSNGLMM) for one-stage IPDMA of DTA studies.
The proposed framework extends the aggregate-data skew-normal model of
\citet{negeri2020skew} to participant-level data by combining Bernoulli
likelihoods with a centred multivariate skew-normal random-effects
distribution. Model parameters are estimated by maximum likelihood using
the Laplace approximation implemented in TMB,
with automatic differentiation used for efficient and accurate derivative
calculations \cite{kristensen2016tmb}. The proposed
methodology makes four principal contributions. First, it provides the first
likelihood-based one-stage IPD framework for DTA meta-analysis that
accommodates asymmetric between-study heterogeneity through multivariate
skew-normal random effects. Second, it directly incorporates participant-level
covariates into both the sensitivity and specificity models. Third, a centred
reparameterization preserves the interpretation of the pooled sensitivity,
pooled specificity, and the between-study variance-covariance parameters.
Finally, because the conventional bivariate normal model is nested within the
proposed framework, investigators can assess departures from normality without
changing the underlying modelling framework.

The proposed methodology is evaluated through extensive simulation studies and
illustrated using an IPDMA of DTA studies. The remainder of the paper is organized as follows.
Section \ref{S2} presents two motivating examples. Section \ref{S3} introduces the
conventional BGLMM and the proposed BSNGLMM. Sections \ref{S4} and \ref{S5} present
the simulation study and real-data application, respectively. Section \ref{S6}
concludes with a discussion.

\section{Motivating Examples}\label{S2}
To motivate the proposed methodology, we consider two published DTA
meta-analysis datasets representing contrasting patterns of between-study
heterogeneity. The first dataset, evaluating abdominal ultrasound and
alpha-fetoprotein for the diagnosis of hepatocellular carcinoma in adults with
chronic liver disease \cite{colli2021abdominal}, comprises 147 studies and is
used to illustrate a situation in which the conventional bivariate normal
random-effects assumption appears reasonable. 

The second dataset, evaluating point-of-care viral load tests for
detecting high HIV viral load among people living with HIV
\cite{Ochodo2022}, comprises 24 studies and provides the basis
for a semi-synthetic IPD example. The published study-level
diagnostic accuracy counts were expanded into participant-level
binary records, preserving the original numbers of true positives,
false negatives, true negatives, and false positives within each
study. Synthetic participant-level age and sex covariates were
then generated to construct a semi-synthetic IPD,
allowing us to illustrate the incorporation of participant-level
covariates within the proposed framework. This approach retains
the observed study-specific diagnostic accuracy patterns while
providing an IPD structure for fitting both the conventional BGLMM
and the proposed BSNGLMM. The resulting dataset is used to
investigate departures from the bivariate normal random-effects
assumption and assess the flexibility of the proposed model
in accommodating participant-level covariates.

\begin{center}
\begin{figure}[h]
\centering
\begin{subfigure}[t]{0.50\textwidth}
    \centering
    \includegraphics[width=\textwidth]
    {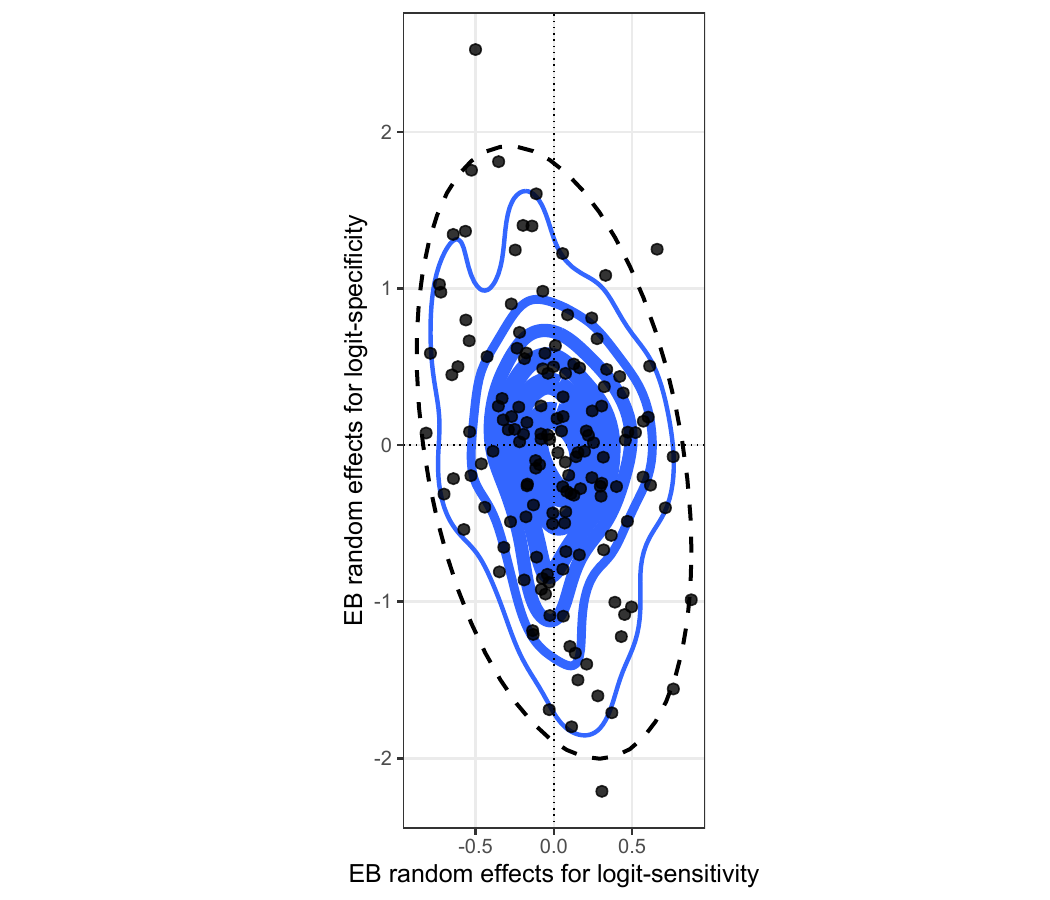}
    \caption{Hepatocellular carcinoma dataset (147 studies).}
    \label{fig:HCC_joint}
\end{subfigure}
\hfill
\begin{subfigure}[t]{0.49\textwidth}
    \centering
    \includegraphics[width=\textwidth]
    {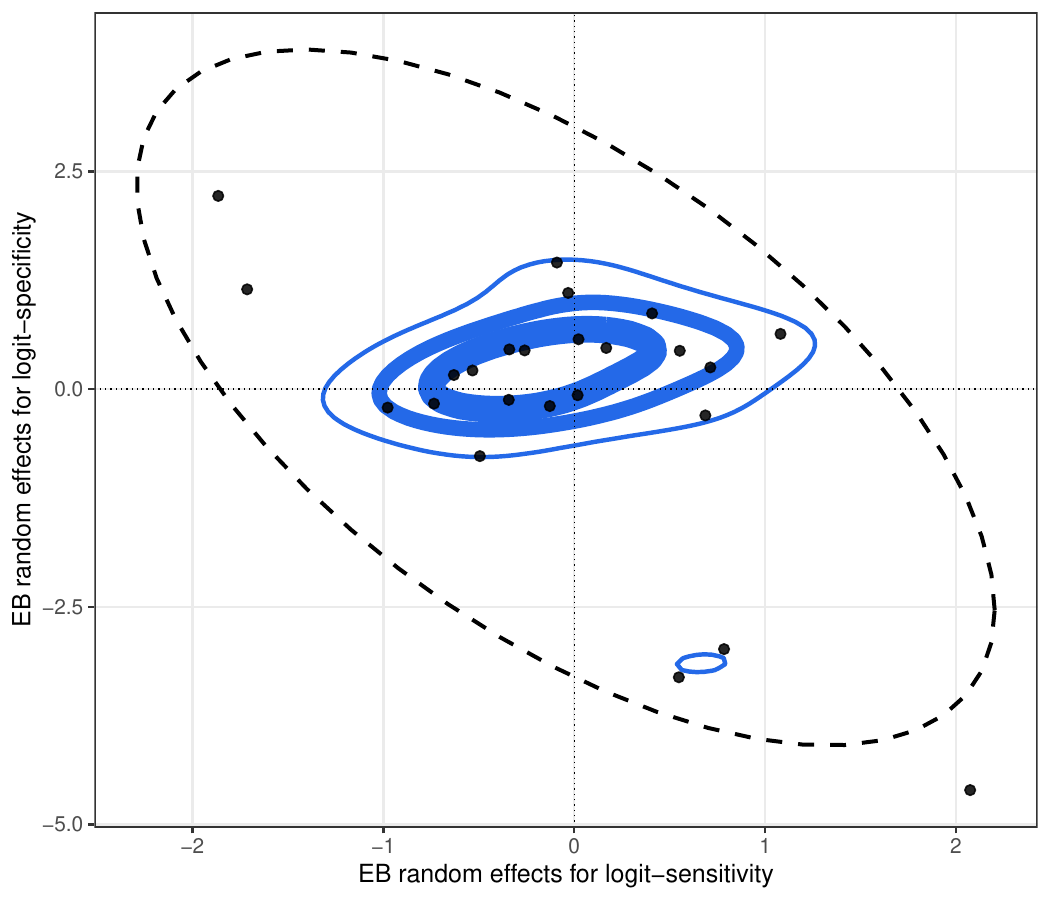}
    \caption{Point-of-care viral load dataset (24 studies).}
    \label{fig:pointofcareVL_joint}
\end{subfigure}
\caption{Joint empirical Bayes estimates of the study-specific
random effects for logit-sensitivity and logit-specificity
obtained from the conventional BGLMM for
(a) the hepatocellular carcinoma dataset from
\citet{colli2021abdominal} and
(b) the semi-synthetic IPD dataset based on 24 studies
from \citet{Ochodo2022}, constructed by preserving the
published diagnostic accuracy counts and introducing
synthetic participant-level age and sex covariates.
Points represent the empirical Bayes estimates,
solid curves denote bivariate kernel-density contours,
and dashed curves represent the fitted 95\% bivariate
normal ellipses.}
\label{fig:joint_RE_examples}
\end{figure}
\end{center}

For comparison, Figure~\ref{fig:HCC_joint} presents the joint empirical Bayes
estimates of the study-specific random effects obtained from the conventional
BGLMM for the hepatocellular carcinoma dataset, comprising 147 studies
\cite{colli2021abdominal}. The joint distribution
exhibits an approximately symmetric and elliptical pattern, suggesting that the
bivariate normal random-effects distribution provides a reasonable
representation of the between-study heterogeneity.

In contrast, Figure~\ref{fig:pointofcareVL_joint} presents the
corresponding empirical Bayes estimates for the semi-synthetic  point-of-care viral load
IPD based on 24 studies. The estimates exhibit a
concentrated central cluster, together with several isolated
observations and asymmetric tail behaviour, suggesting
departures from the symmetric elliptical structure implied
by the bivariate normal random-effects assumption.
These features motivate the use of the proposed BSNGLMM
as a flexible alternative for modelling between-study
heterogeneity.

To complement the graphical assessment, we formally evaluated the multivariate normality assumption using both the classical Henze--Zirkler (HZ) test \cite{henze1990class} and the weighted HZ (WHZ) test proposed by \citet{bedada2026methods}. For the hepatocellular carcinoma dataset, the classical HZ test yielded a $p$-value of 0.44, while the WHZ test yielded 0.75. Thus, neither test provided evidence against the bivariate normality assumption, consistent with the approximately elliptical pattern observed in the joint empirical Bayes estimates in Figure~\ref{fig:HCC_joint}. In contrast, for the semi-synthetic point-of-care viral load dataset, the classical HZ test yielded a $p$-value of 0.004, providing strong evidence against multivariate normality at the 5\% significance level, whereas the WHZ test yielded a $p$-value of 0.080 and rejecting multivariate normality at the 10\% significance level. Taken together with the graphical diagnostics, these contrasting findings illustrate that the bivariate normal random-effects assumption may be reasonable for some IPDMA but questionable for others, motivating the development of a more flexible random-effects model such as the proposed BSNGLMM.

\section{Methods}\label{S3}

\subsection{The Conventional Bivariate Generalized Linear Mixed Model}

Suppose IPD are available from $K$ independent
DTA studies indexed by $i=1,\ldots,K$. Within study $i$,
let $y_{1im}\in\{0,1\}$ denote the indicator of a correct test result for the
$m$th diseased participant ($D_{im}=1$), $m=1,\ldots,n_{1i}$, and let
$y_{0ij}\in\{0,1\}$ denote the indicator of a correct test result for the $j$th
non-diseased participant ($D_{ij}=0$), $j=1,\ldots,n_{0i}$. Thus,
$y_{1im}=1$ and $y_{1im}=0$ correspond to true-positive and false-negative
results, respectively, whereas $y_{0ij}=1$ and $y_{0ij}=0$ correspond to
true-negative and false-positive results.

To accommodate participant-level heterogeneity, let
$A_{i\ell}^{*}$ denote a centred continuous covariate (e.g., age) and
$S_{i\ell}$ denote a binary covariate (e.g., sex), where $\ell$ indexes
participants. Centering the continuous covariate improves numerical stability
and facilitates interpretation of the intercept parameters.

The conventional one-stage BGLMM
models the probabilities of correct classification through separate logistic
regression models for diseased and non-diseased participants,

$y_{1im}\mid u_{1i} \sim
\text{Bernoulli}(p_{1im});
y_{0ij}\mid u_{0i} \sim
\text{Bernoulli}(p_{0ij}),$ where 
\[
\logit(p_{1im})
=
\beta_1
+
u_{1i}
+
\gamma_{A,1}A_{1im}^{*}
+
\gamma_{S,1}S_{1im}
;\]
\[
\logit(p_{0ij})
=
\beta_0
+
u_{0i}
+
\gamma_{A,0}A_{0ij}^{*}
+
\gamma_{S,0}S_{0ij}.
\]

Here, $\beta_1$ and $\beta_0$ denote the overall logit-sensitivity
and logit-specificity, respectively, while
$\gamma_{A,1}$, $\gamma_{S,1}$,
$\gamma_{A,0}$ and $\gamma_{S,0}$
represent the effects of participant-level covariates.

A key assumption of the conventional BGLMM is that the study-specific random
effects follow a bivariate normal distribution,

$
\mathbf u_i
=
\begin{pmatrix}
u_{1i}\\
u_{0i}
\end{pmatrix}
\sim
N_2
\left(
\mathbf 0,
\boldsymbol\Sigma
\right),
$ where $\boldsymbol\Sigma
=
\begin{pmatrix}
\sigma_1^2 & \sigma_{12}\\
\sigma_{12} & \sigma_2^2
\end{pmatrix}.
$

The zero-mean assumption ensures that the fixed intercepts retain a
population-average interpretation, whereas the covariance matrix
$\boldsymbol{\Sigma}$ characterizes the magnitude of between-study
heterogeneity in logit-sensitivity and logit-specificity together with their
correlation.

Conditional on the participant-level covariates, $E\!\left(
u_{1i}
\right)
=
E\!\left(
u_{0i}
\right)
=
0,$ so that $E
\left[
\logit(p_{1im})
\mid
A_{1im}^{*},
S_{1im}
\right]
=
\beta_1
+
\gamma_{A,1}A_{1im}^{*}
+
\gamma_{S,1}S_{1im},$ and $E
\left[
\logit(p_{0ij})
\mid
A_{0ij}^{*},
S_{0ij}
\right]
=
\beta_0
+
\gamma_{A,0}A_{0ij}^{*}
+
\gamma_{S,0}S_{0ij}.$

Consequently, the covariance matrix
$\boldsymbol{\Sigma}$ completely describes the
between-study heterogeneity under the conventional BGLMM.

\subsection*{Likelihood-Based Inference}

Let $\boldsymbol\theta
=
(
\beta_1,
\beta_0,
\gamma_{A,1},
\gamma_{S,1},
\gamma_{A,0},
\gamma_{S,0},
\sigma_1^2,
\sigma_2^2,
\sigma_{12}
)^\top .$ The contribution of study $i$ to the likelihood is

\[
L_i(\boldsymbol\theta)
=
\int
\int
\left[
\prod_{m=1}^{n_{1i}}
P(y_{1im}\mid u_{1i})
\prod_{j=1}^{n_{0i}}
P(y_{0ij}\mid u_{0i})
\right]
f_N(\mathbf u_i)
\,d\mathbf u_i,
\]

where $P(y_{1im}\mid u_{1i})
=
p_{1im}^{y_{1im}}
(1-p_{1im})^{1-y_{1im}},$ $P(y_{0ij}\mid u_{0i})
=
p_{0ij}^{y_{0ij}}
(1-p_{0ij})^{1-y_{0ij}},$ and
$f_N(\mathbf u_i)$ denotes the bivariate normal density with mean
$\mathbf0$ and covariance matrix $\boldsymbol\Sigma$.

The full likelihood is therefore $L(\boldsymbol\theta)
=
\prod_{i=1}^{K}
L_i(\boldsymbol\theta),$ with corresponding log-likelihood $\ell(\boldsymbol\theta)
=
\sum_{i=1}^{K}
\log
L_i(\boldsymbol\theta).$
Because the likelihood involves integration over the bivariate random effects,
closed-form evaluation is not available. The conventional BGLMM was fitted by
maximum likelihood using adaptive Gauss--Hermite quadrature (AGHQ) \cite{pinheiro1995approximations} as implemented in
the \texttt{mixed\_model()} function of the \texttt{GLMMadaptive} R package
\cite{rizopoulos2023glmmadaptive}.

\subsection{Properties of the Multivariate Skew-Normal Distribution}

The proposed methodology extends the conventional BGLMM by replacing the
multivariate normal random-effects distribution with a multivariate
skew-normal distribution. We therefore briefly review the properties of the
multivariate skew-normal distribution required for the subsequent
methodological development.

Following \citet{azzalini1996multivariate} and \citet{azzalini2013skew}, a
$p$-dimensional random vector $\mathbf U$ is said to follow a multivariate
skew-normal distribution if
$
\mathbf U
\sim
SN_p(\boldsymbol{\xi},\boldsymbol{\Omega},\boldsymbol{\alpha}),
$
where $\boldsymbol{\xi}\in\mathbb R^p$ is a location vector,
$\boldsymbol{\Omega}$ is a positive-definite scale matrix, and
$\boldsymbol{\alpha}\in\mathbb R^p$ is a shape vector controlling the
direction and magnitude of skewness. Under the direct parameterization used
in this paper, its density is
$
f(\mathbf u)
=
2
\phi_p(\mathbf u;\boldsymbol{\xi},\boldsymbol{\Omega})
\Phi\left\{
\boldsymbol{\alpha}^{\top}
\boldsymbol{\omega}^{-1}
(\mathbf u-\boldsymbol{\xi})
\right\},
$
where $\phi_p(\cdot)$ denotes the $p$-variate normal density,
$\Phi(\cdot)$ denotes the standard normal cumulative distribution function,
and
$
\boldsymbol{\omega}
=
\operatorname{diag}
\left(
\sqrt{\Omega_{11}},\ldots,\sqrt{\Omega_{pp}}
\right).
$
The corresponding correlation matrix is
$
\bar{\boldsymbol{\Omega}}
=
\boldsymbol{\omega}^{-1}
\boldsymbol{\Omega}
\boldsymbol{\omega}^{-1}.
$

The multivariate skew-normal distribution extends the multivariate normal
distribution by introducing skewness while preserving many of its analytical
properties. In particular,
$
SN_p(\boldsymbol{\xi},\boldsymbol{\Omega},\mathbf0)
=
N_p(\boldsymbol{\xi},\boldsymbol{\Omega}),
$
showing that the multivariate normal distribution is nested within the
skew-normal family.

Unlike the multivariate normal distribution, however, the location parameter
$\boldsymbol{\xi}$ does not generally coincide with the mean. To express the
first two moments, define
$
\bar{\boldsymbol{\delta}}
=
\frac{
\bar{\boldsymbol{\Omega}}\boldsymbol{\alpha}
}{
\sqrt{
1+
\boldsymbol{\alpha}^{\top}
\bar{\boldsymbol{\Omega}}
\boldsymbol{\alpha}
}
},
$
and let
$
\boldsymbol{\delta}
=
\boldsymbol{\omega}\bar{\boldsymbol{\delta}}.
$
Then
$
E(\mathbf U)
=
\boldsymbol{\xi}
+
\sqrt{\frac{2}{\pi}}
\boldsymbol{\delta},
$
and
$
\mathrm{Var}(\mathbf U)
=
\boldsymbol{\Omega}
-
\frac{2}{\pi}
\boldsymbol{\delta}
\boldsymbol{\delta}^{\top}.
$

Thus, $\boldsymbol{\Omega}$ is a scale matrix rather than the covariance
matrix of $\mathbf U$ when $\boldsymbol{\alpha}\neq\mathbf0$. The distinction
between the scale matrix and the covariance matrix is important for the
proposed random-effects model because the latter represents the
between-study variance-covariance structure.

These moment expressions are obtained from the cumulant generating function
of the multivariate skew-normal distribution. Detailed derivations of the
first and second moments are provided in
Appendix~\ref{app:skewnormal_moments}.

Because $E(\mathbf U)\neq\mathbf0$ whenever
$\boldsymbol{\alpha}\neq\mathbf0$, the standard skew-normal
parameterization cannot be directly incorporated into the proposed
generalized linear mixed model while retaining centred random effects.
A centred reparameterization is therefore required and is developed in the
following subsection.
\subsection{The Proposed Bivariate Skew-Normal Generalized Linear Mixed Model}

The proposed BSNGLMM retains the hierarchical generalized linear mixed
modelling framework of the conventional BGLMM. The conditional Bernoulli
models, participant-level covariates, and linear predictors remain
unchanged. The only modification is the distribution assigned to the
study-specific random effects, thereby allowing asymmetric between-study
heterogeneity.

Accordingly, $
y_{1im}\mid u_{1i}
\sim
\mathrm{Bernoulli}(p_{1im}),
\qquad
y_{0ij}\mid u_{0i}
\sim
\mathrm{Bernoulli}(p_{0ij}),
$
where

\[
\logit(p_{1im})
=
\beta_1
+
u_{1i}
+
\gamma_{A,1}A_{1im}^{*}
+
\gamma_{S,1}S_{1im}
;\]
\[
\logit(p_{0ij})
=
\beta_0
+
u_{0i}
+
\gamma_{A,0}A_{0ij}^{*}
+
\gamma_{S,0}S_{0ij}.
\]

Consequently, the interpretation of the regression coefficients remains
unchanged. Specifically, $\beta_1$ and $\beta_0$ represent the
overall logit-sensitivity and logit-specificity, respectively,
whereas $\gamma_{A,1}$, $\gamma_{S,1}$, $\gamma_{A,0}$ and
$\gamma_{S,0}$ quantify the effects of the participant-level covariates.

The study-specific random effects are assumed to follow
$
\mathbf u_i
\sim
SN_2
(\boldsymbol{\xi},\boldsymbol{\Omega},\boldsymbol{\alpha}),
$
where $\boldsymbol{\alpha}=(\alpha_1,\alpha_2)^\top$ controls the direction
and magnitude of skewness.


To preserve the interpretation of the fixed-effect parameters in the
conventional BGLMM, the study-specific random effects are required to satisfy
$E(\mathbf u_i)=\mathbf0$. From the first-moment expression given in Appendix A,
$
E(\mathbf u_i)
=
\boldsymbol{\xi}
+
\sqrt{\frac{2}{\pi}}
\boldsymbol{\delta}.
$
Imposing the centring constraint $E(\mathbf u_i)=\mathbf0$ therefore yields
$
\boldsymbol{\xi}
=
-\sqrt{\frac{2}{\pi}}
\boldsymbol{\delta}.
$

Accordingly, the centred random-effects distribution is specified as
$
\mathbf u_i
\sim
SN_2
\left(
-\sqrt{\frac{2}{\pi}}\boldsymbol{\delta},
\boldsymbol{\Omega},
\boldsymbol{\alpha}
\right),
$
which guarantees $E(\mathbf u_i)=\mathbf0$. Its covariance matrix is
$
\mathrm{Var}(\mathbf u_i)
=
\boldsymbol{\Omega}
-
\frac{2}{\pi}
\boldsymbol{\delta}
\boldsymbol{\delta}^{\top}.
$
To retain the conventional interpretation of the between-study
variance-covariance parameters, we define
$
\boldsymbol{\Sigma}
=
\mathrm{Var}(\mathbf u_i).
$
Thus,
$
\boldsymbol{\Sigma}
=
\boldsymbol{\Omega}
-
\frac{2}{\pi}
\boldsymbol{\delta}
\boldsymbol{\delta}^{\top},
$
or equivalently,
$
\boldsymbol{\Omega}
=
\boldsymbol{\Sigma}
+
\frac{2}{\pi}
\boldsymbol{\delta}
\boldsymbol{\delta}^{\top}.
$

Hence, the centred skew-normal random-effects distribution is expressed in
terms of the interpretable covariance matrix $\boldsymbol{\Sigma}$ and shape
vector $\boldsymbol{\alpha}$, preserving the interpretation of the
between-study variance-covariance parameters while accommodating asymmetric
between-study heterogeneity.

When $\boldsymbol{\alpha}=\mathbf0$, it follows that
$\bar{\boldsymbol{\delta}}=\mathbf0$,
$\boldsymbol{\delta}=\mathbf0$,
$\boldsymbol{\xi}=\mathbf0$, and
$\boldsymbol{\Omega}=\boldsymbol{\Sigma}$. Consequently,
$
\mathbf u_i
\sim
N_2(\mathbf0,\boldsymbol{\Sigma}),
$
showing that the proposed BSNGLMM reduces exactly to the conventional BGLMM.

\subsection{Parameter Estimation and Statistical Inference}

Let
\[
\boldsymbol{\theta}
=
(\boldsymbol{\beta}^{\top},
\boldsymbol{\gamma}^{\top},
\boldsymbol{\Sigma},
\boldsymbol{\alpha})^{\top}
\]
denote the vector of unknown model parameters, where
$\boldsymbol{\beta}$ contains the fixed-effect parameters,
$\boldsymbol{\gamma}$ denotes additional regression parameters when
participant-level covariates are included, $\boldsymbol{\Sigma}$ characterizes
the between-study variance--covariance structure, and
$\boldsymbol{\alpha}$ governs the shape of the bivariate skew-normal
random-effects distribution. Under the proposed centred parameterization,
the study-specific random effects are constructed to have mean zero, so that
the fixed effects retain their overall interpretation on the linear-predictor
scale.

Model parameters were estimated by maximum likelihood using TMB \cite{kristensen2016tmb}. The marginal likelihood requires
integration over the study-specific bivariate random effects and does not have
a closed-form expression under the skew-normal random-effects distribution.
Rather than performing numerical quadrature over the random-effects
distribution, TMB approximates this integral using a Laplace approximation.
Specifically, if
$\mathbf{u}=(\mathbf{u}_1^\top,\ldots,\mathbf{u}_K^\top)^\top$ denotes the
collection of latent random effects and
$\ell_c(\boldsymbol{\theta},\mathbf{u})$ denotes the corresponding complete
log-likelihood; the marginal log-likelihood is
\[
\ell(\boldsymbol{\theta})
=
\log
\int
\exp\left\{
\ell_c(\boldsymbol{\theta},\mathbf{u})
\right\}
\,d\mathbf{u}.
\]
TMB approximates this integral around the conditional mode
\[
\widehat{\mathbf{u}}(\boldsymbol{\theta})
=
\arg\max_{\mathbf{u}}
\ell_c(\boldsymbol{\theta},\mathbf{u}).
\]
This approach avoids the rapidly increasing computational burden associated
with multidimensional quadrature while retaining the likelihood contribution
of the latent bivariate random effects.

The proposed model was implemented in C++ and fitted using
\texttt{R} \cite{r2024r} through the TMB package \cite{kristensen2016tmb}. TMB uses automatic differentiation to evaluate the objective
function and its derivatives with respect to the model parameters. Parameters
subject to constraints were estimated on appropriate unconstrained scales and
transformed internally to ensure a valid between-study variance--covariance
matrix and admissible values of the random-effects distribution parameters.
After integrating out the study-specific random effects using the Laplace
approximation, the remaining model parameters were estimated by numerically
minimizing the resulting approximate marginal negative log-likelihood.

Statistical inference was based on the curvature of the fitted approximate
marginal likelihood. Following optimization, approximate standard errors were
obtained using the \texttt{sdreport} functionality in TMB. For a parameter
$\theta_j$, an approximate 95\% confidence interval (CI) was constructed as
\[
\widehat{\theta}_j
\pm
1.96\,\widehat{\operatorname{SE}}
(\widehat{\theta}_j),
\]
on the estimation scale where appropriate. For parameters estimated on a
transformed scale, uncertainty was propagated to the scale of interest using
the delta method through TMB's automatic-differentiation framework.

For the pooled diagnostic accuracy measures, sensitivity and specificity were
obtained by transforming the corresponding fixed-effect estimates from the
logit scale,
\[
\widehat{\mathrm{Se}}
=
\operatorname{logit}^{-1}(\widehat{\beta}_1),
\qquad
\widehat{\mathrm{Sp}}
=
\operatorname{logit}^{-1}(\widehat{\beta}_0).
\]
Approximate 95\% CIs for pooled sensitivity and specificity were constructed
on the logit scale and subsequently back-transformed to the probability scale.
The same likelihood-based framework was used to estimate the between-study
variance and covariance components and the skewness parameters of the
proposed model.

\subsection{Model Comparison}

The proposed BSNGLMM was compared with the conventional
BGLMM using the Akaike information criterion (AIC)
and a parametric bootstrap likelihood-ratio test (LRT). The AIC was calculated as
\[
\mathrm{AIC}
=
-2\ell(\widehat{\boldsymbol{\theta}})+2q,
\]
where $\ell(\widehat{\boldsymbol{\theta}})$ denotes the
maximized log-likelihood and $q$ is the number of
estimated model parameters. Lower AIC values indicate
a preferred balance between model fit and complexity. To formally assess the need for skew-normal random
effects, we tested
\[
H_0:\boldsymbol{\alpha}=(0,0)^\top
\quad\text{versus}\quad
H_1:\boldsymbol{\alpha}\neq(0,0)^\top.
\]
Under the null hypothesis, the BSNGLMM reduces to
the conventional BGLMM. The observed LRT statistic was calculated as
\[
T_{\mathrm{obs}}
=
2\left[
\ell(\widehat{\boldsymbol{\theta}}_{\mathrm{BSNGLMM}})
-
\ell(\widehat{\boldsymbol{\theta}}_{\mathrm{BGLMM}})
\right].
\]
Because parameter identifiability and likelihood behaviour near the symmetry of skew-normal shape parameters may influence the null distribution of the test statistic, thus affecting the finite-sample performance of the standard chi-square reference distribution, we assessed statistical significance using a parametric bootstrap to obtain an empirical null distribution of the LRT statistic \cite{halekoh2014kenward, sinha2009bootstrap}. 

Specifically, bootstrap datasets were generated under the fitted BGLMM using its maximum likelihood estimates. For each bootstrap dataset, both the BGLMM and BSNGLMM were refitted using the same estimation procedures as those applied to the original data. The bootstrap $p$-value was then estimated as
\[
\widehat{p}_{\mathrm{boot}}
=
\frac{
1+\sum_{b=1}^{B}
I(T_b^*\geq T_{\mathrm{obs}})
}{
B+1
},
\]
where $T_b^*$ is the LRT statistic from bootstrap replication $b$. We have successfully implemented this approach using bootstrap samples of size $B=1000$.

\section{Simulation study}\label{S4}

\subsection{Simulation Design}
An extensive simulation study was conducted to evaluate the finite-sample
performance of the proposed BSNGLMM and compare it with the conventional
BGLMM. Model performance was assessed in terms of empirical bias, root mean
squared error (RMSE), coverage probability (CP), and CI
width for the pooled sensitivity, pooled specificity, and the between-study
variance-covariance parameters. A total of 720 simulation scenarios were considered by
varying the true pooled sensitivity and specificity, the between-study
variance-covariance parameters, the skewness parameters, the number of studies
($K$), the average study size ($n$), and the disease prevalence ($\pi$).

To guide the specification of realistic simulation settings, we analyzed 561
meta-analyses of diagnostic test accuracy studies published in the
\emph{Cochrane Database of Systematic Reviews} between 2011 and 2022. The
simulation parameters were selected to reflect the empirical ranges observed
across these meta-analyses, thereby ensuring that the simulated scenarios are
representative of those encountered in practice. The complete simulation
design is described below.

\begin{enumerate}
    \item The overall logit-sensitivity and logit-specificity: $(\beta_1,\beta_0)\in\{(0.00,1.39),\ (1.39,1.73),\ (2.20,2.94)\}$.

    \item The between-study variances: $(\sigma_1^2,\sigma_2^2)\in\{(0.40,0.50),\ (1.30,2.02)\}$.

    \item The between-study covariance parameter: $\sigma_{12}\in\{-0.02,\,-0.18\}$.

    \item Skewness parameters: $(\alpha_1,\alpha_2)\in\{(0.00,0.00),\ (-1.55,-2.06),\ (1.55,2.06)\}$.

    \item The average study sample size: $n\in\{100,\,300\}$, where the realized study size was generated from a Poisson distribution with mean $n$.

    \item The disease prevalence: $\pi\in\{0.20,\,0.40\}$.

    \item The number of studies in the meta-analysis: $K\in\{10,\,20,\,40,\,60,\,80\}$.
\end{enumerate}

Using the parameter settings described above, IPD were
generated under centred bivariate skew-normal random-effects distributions, and
the performance of the conventional BGLMM and the proposed BSNGLMM was compared. The data simulation procedure was as follows.

\begin{enumerate}
    \item For each study \(i=1,\ldots,K\), a study-specific pair of latent
logit-sensitivity and logit-specificity random effects was generated using the centred parameterization developed in Section 3.3. The
random-effects vector $\boldsymbol{u}_i=(u_{1i},u_{0i})^\top$
was generated from the centred bivariate skew-normal distribution $\boldsymbol{u}_i
\sim
SN_2\!\left(
-\sqrt{\frac{2}{\pi}}\boldsymbol{\delta},
\boldsymbol{\Omega},
\boldsymbol{\alpha}
\right),$
    
    \item The study-specific intercepts for logit-sensitivity and logit-specificity were then constructed as
    
    $\eta_{1i}=\beta_1+u_{1i},
\qquad
\eta_{0i}=\beta_0+u_{0i}$.

    \item For each study, we generated the total sample size from a Poisson distribution with mean \(n\). We then generated the true disease status independently for each participant from a Bernoulli distribution with probability \(\pi\), the scenario-specific prevalence.
    
  \item Participant-level covariates were generated independently for each
individual. Sex, denoted by $S_{ij}$, was generated from a
Bernoulli$(0.5)$ distribution, while age, denoted by $A_{ij}$, was generated
from a truncated normal distribution with mean 60 years, standard deviation
12 years, and support $[18,90]$. Age was centred at 60 years and scaled by 10
as
\[
A_{ij}^{\ast}
=
\frac{A_{ij}-60}{10},
\]
so that a one-unit increase in $A_{ij}^{\ast}$ corresponds to a 10-year
increase in age. The covariate effects in the data-generating model were set
to $\gamma_{A,1}=0.50,\qquad
\gamma_{A,0}=-0.50,\qquad
\gamma_{S,1}=0.30,\qquad
\gamma_{S,0}=-0.30.$
    \item Conditional on disease status, study-specific random effects, and covariates, we generated the probability of correct classification from a logistic model. For diseased participants,
    $\logit(p_{1ij})=\eta_{1i}+\gamma_{A,1}A_{ij}^\ast+\gamma_{S,1}S_{ij},$ whereas for non-diseased participants, $\logit(p_{0ij})=\eta_{0i}+\gamma_{A,0}A_{ij}^\ast+\gamma_{S,0}S_{ij}$.

\item For each participant, a binary correct-classification outcome was generated from a Bernoulli distribution with probability given in Step~5, that is, $Y_{ij} \sim \mathrm{Bernoulli}(p_{ij}),$
where \(p_{ij} = p_{1ij}\) for diseased participants and \(p_{ij} = p_{0ij}\) for non-diseased participants.
\end{enumerate}

\subsection{Simulation Results}

\begin{figure}[h]
  \centering
  \includegraphics[width=1\textwidth]{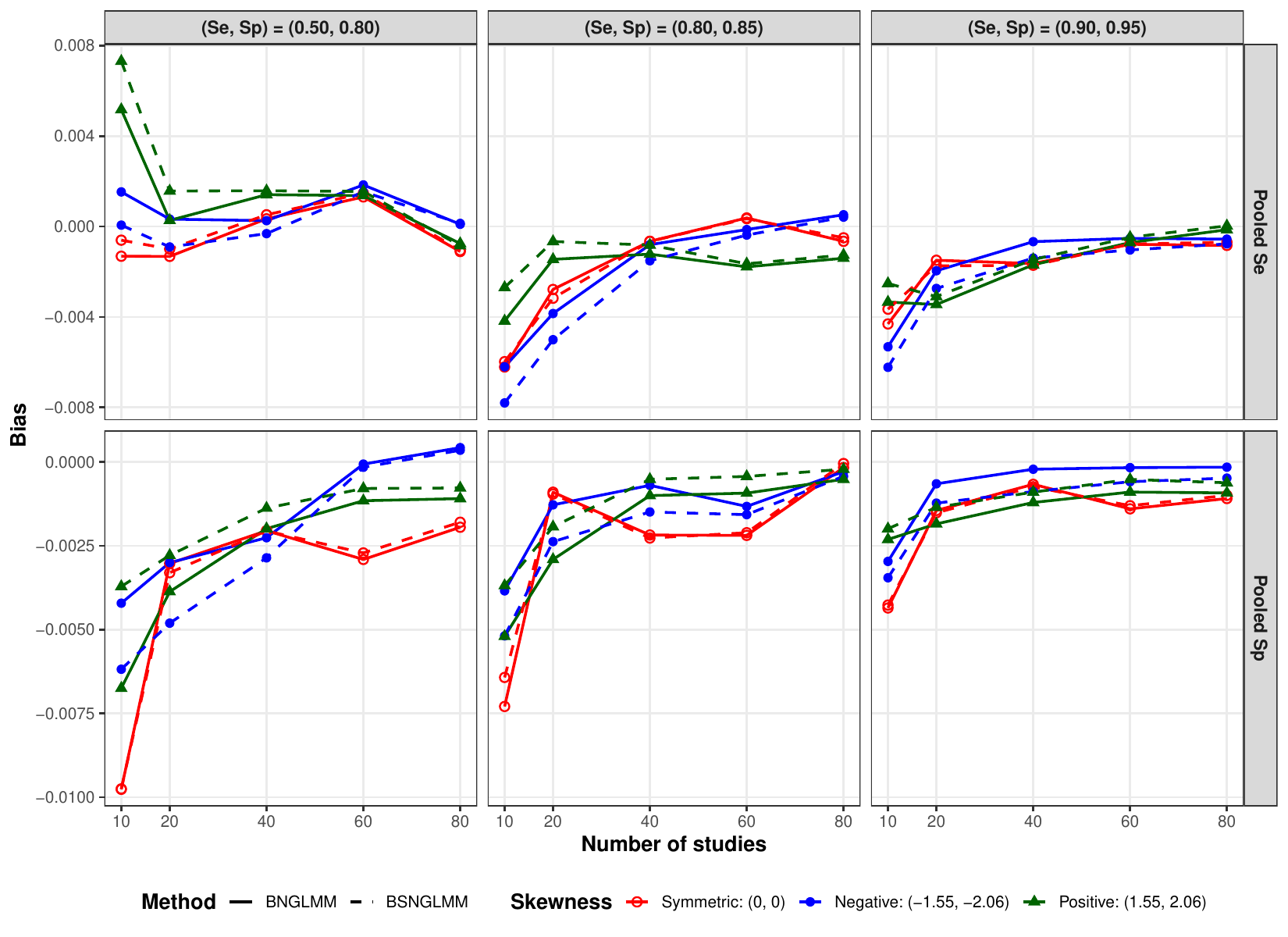}
  \caption{Bias of pooled Se and Sp for BGLMM and BSNGLMM when the number of participants in each group is small, $(\sigma^{2}_{1}, \sigma^{2}_{2}, \sigma_{12}) = (1.30, 2.02, -0.18)$ and different
combinations of true (Se, Sp) and skewness. } \label{fig:bias_SeSp}
\end{figure}

\begin{figure}[h]
  \centering
  \includegraphics[width=1\textwidth]{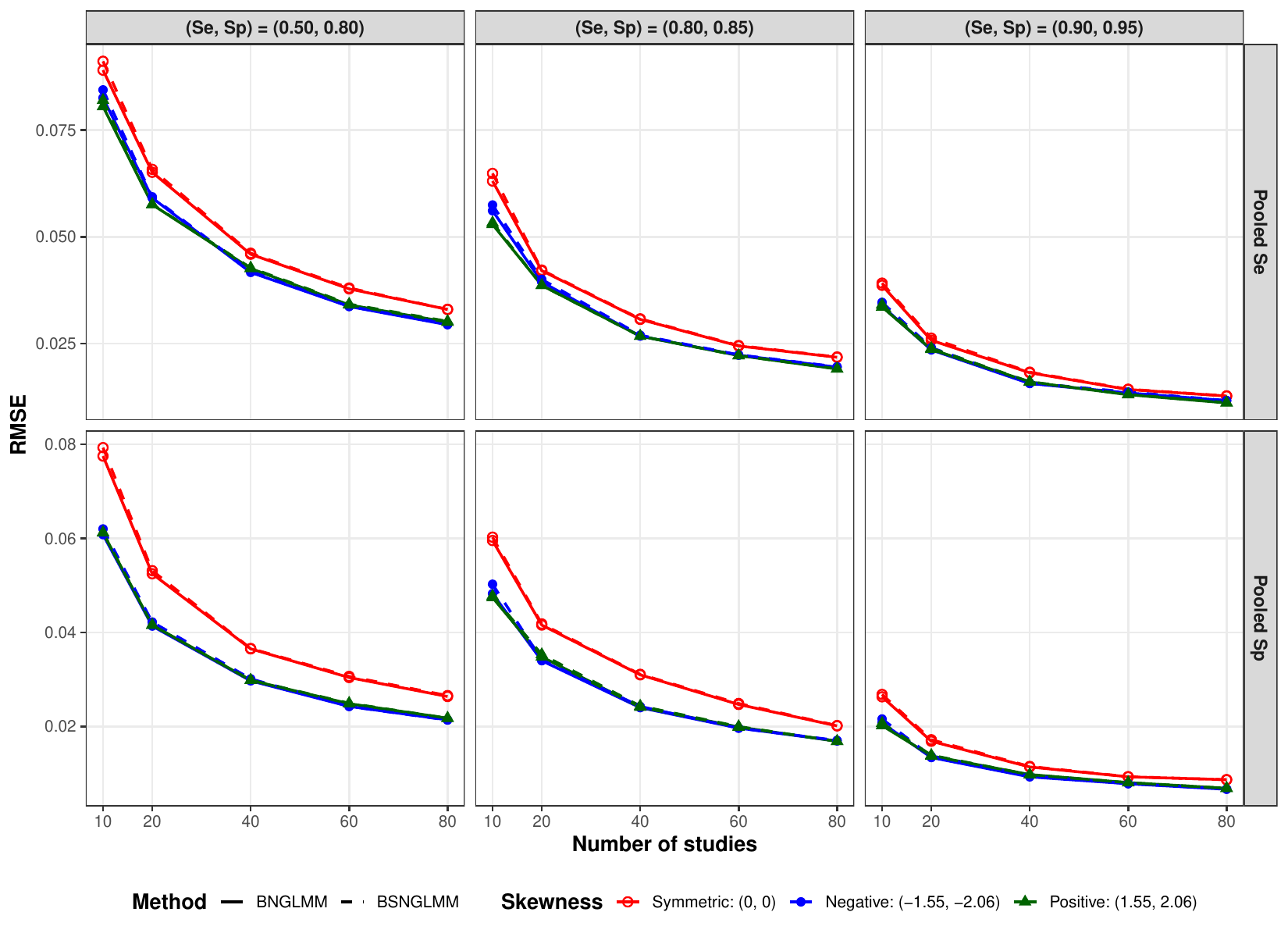}
  \caption{RMSE of pooled Se and Sp for BGLMM and BSNGLMM when the number of participants in each group is small, $(\sigma^{2}_{1}, \sigma^{2}_{2}, \sigma_{12}) = (1.30, 2.02, -0.18)$ and different
combinations of true (Se, Sp) and skewness. }  \label{fig:rmse_SeSp}
\end{figure}

\begin{figure}[h]
  \centering
  \includegraphics[width=1\textwidth]{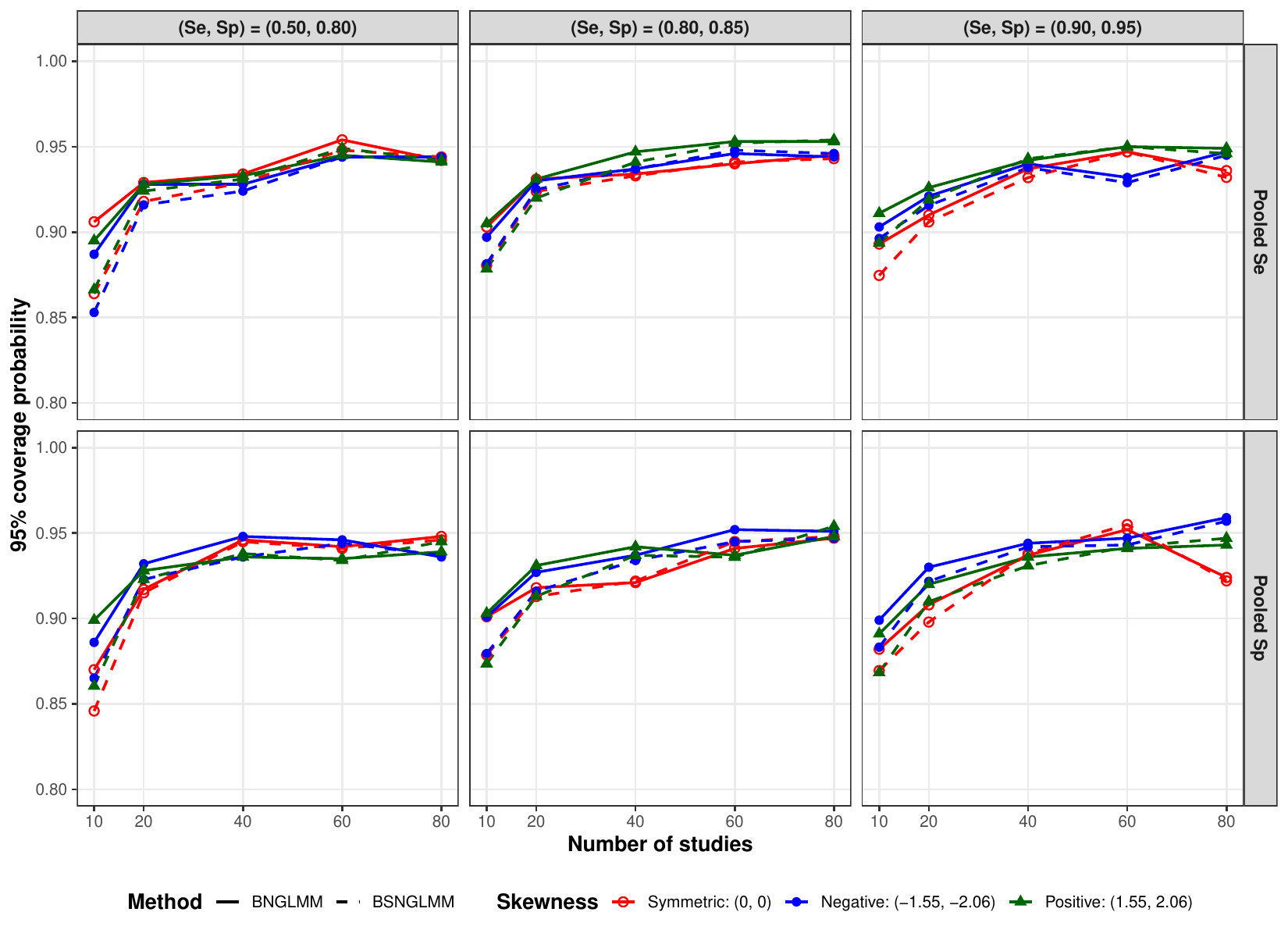}
  \caption{95\% CP of pooled Se and Sp for BGLMM and BSNGLMM when the number of participants in each group is small, $(\sigma^{2}_{1}, \sigma^{2}_{2}, \sigma_{12}) = (1.30, 2.02, -0.18)$ and different
combinations of true (Se, Sp) and skewness. }  \label{fig:cp_SeSp}
\end{figure}

\begin{figure}[h]
  \centering
  \includegraphics[width=1\textwidth]{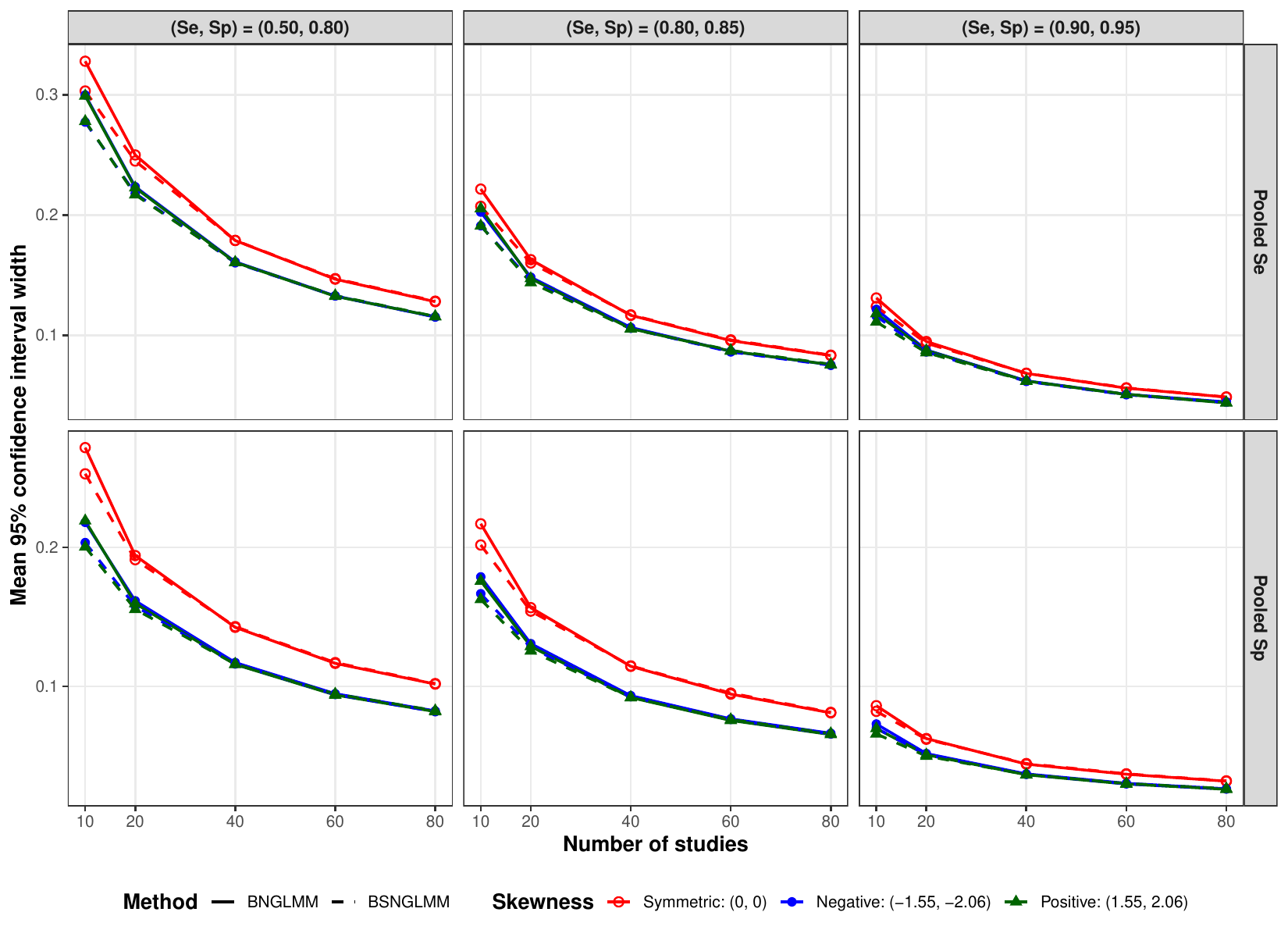}
  \caption{95\% CIW of pooled Se and Sp for BGLMM and BSNGLMM when the number of participants in each group is small, $(\sigma^{2}_{1}, \sigma^{2}_{2}, \sigma_{12}) = (1.30, 2.02, -0.18)$ and different
combinations of true (Se, Sp) and skewness. } \label{fig:ciwidth_SeSp}
\end{figure}

\begin{figure}[h]
  \centering
  \includegraphics[width=1\textwidth]{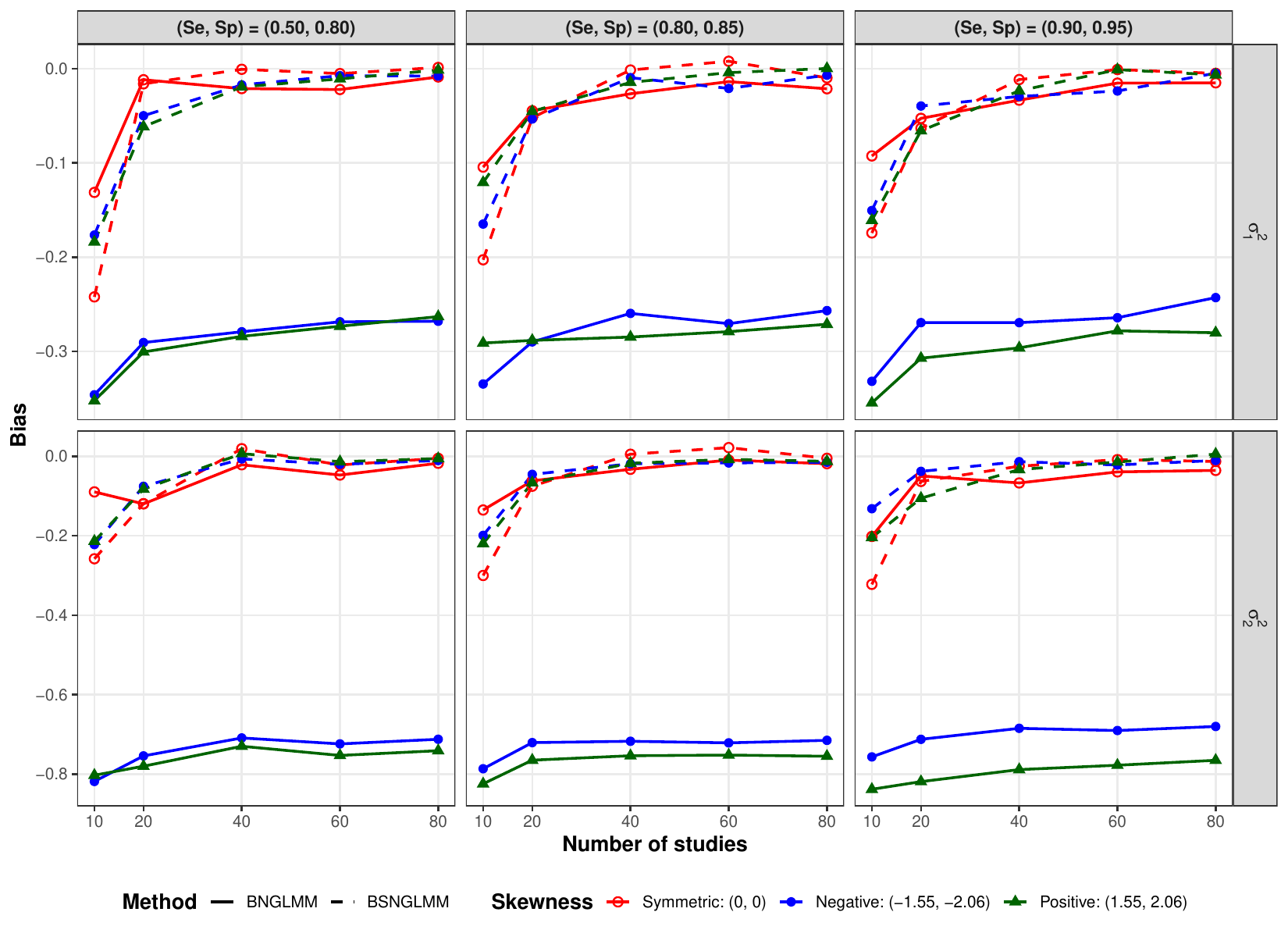}
  \caption{Bias of $\sigma_1^2$ and $\sigma_2^2$ for BGLMM and BSNGLMM when the number of participants in each group is small, $(\sigma^{2}_{1}, \sigma^{2}_{2}, \sigma_{12}) = (1.30, 2.02, -0.18)$ and different
combinations of true (Se, Sp) and skewness.}  \label{fig:bias_variance}
\end{figure}

\begin{figure}[h]
  \centering
  \includegraphics[width=1\textwidth]{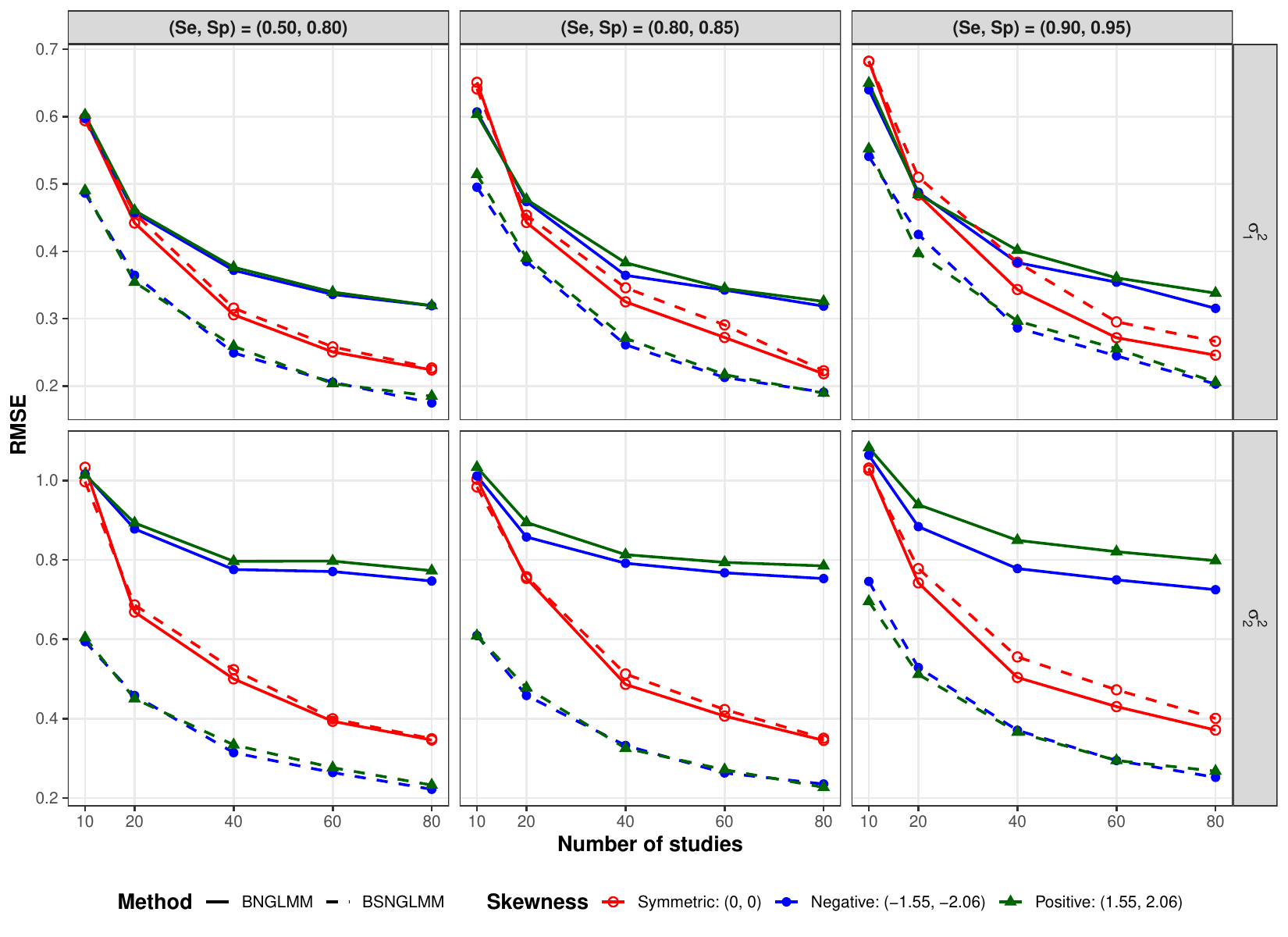}
  \caption{RMSE of $\sigma_1^2$ and $\sigma_2^2$ for BGLMM and BSNGLMM when the number of participants in each group is small, $(\sigma^{2}_{1}, \sigma^{2}_{2}, \sigma_{12}) = (1.30, 2.02, -0.18)$ and different
combinations of true (Se, Sp) and skewness.}  \label{fig:rmse_variance}
\end{figure}

\begin{figure}[h]
  \centering
  \includegraphics[width=1\textwidth]{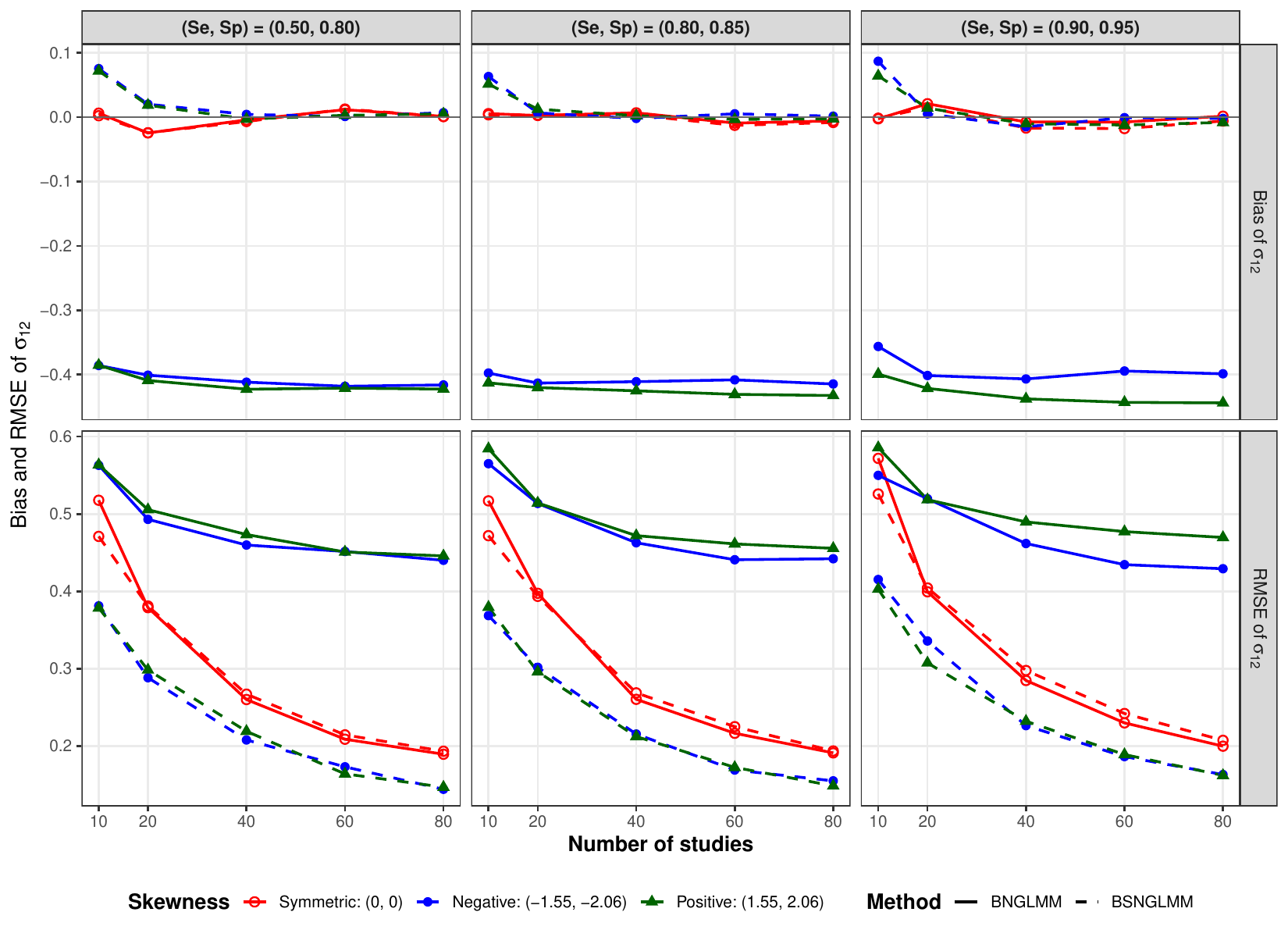}
  \caption{Bias and RMSE of $\sigma_{12}$ for BGLMM and BSNGLMM when the number of participants in each group is small, $(\sigma^{2}_{1}, \sigma^{2}_{2}, \sigma_{12}) = (1.30, 2.02, -0.18)$ and different
combinations of true (Se, Sp) and skewness.} \label{fig:bias_rmse_covariance}
\end{figure}

Figures~\ref{fig:bias_SeSp}--\ref{fig:bias_rmse_covariance} summarize the
finite-sample performance of the conventional BGLMM and the proposed
BSNGLMM under a representative simulation scenario with a small study sample
size, disease prevalence of 40\%, between-study variances
$(\sigma_1^2,\sigma_2^2)=(1.30,\,2.02)$, between-study covariance
$\sigma_{12}=-0.18$, varying number of studies, three combinations of true
sensitivity and specificity, and three skewness settings of the centred
bivariate skew-normal random-effects distribution. Results for the
remaining simulation scenarios exhibited similar patterns and are presented
in the online Ancillary Files.

Figure~\ref{fig:bias_SeSp} presents the empirical bias of the estimated pooled sensitivity and pooled specificity for the BNGLMM and the proposed BSNGLMM. Under symmetric random effects (\(\alpha_1=\alpha_2=0\)), the two methods exhibited comparable empirical biases, with differences generally diminishing as the number of studies increased. Under negative skewness, both methods showed reductions in absolute bias with increasing numbers of studies, although neither method consistently yielded smaller bias across all combinations of true sensitivity and specificity. Similarly, under positive skewness, the relative performance of the two methods varied across simulation settings, with the BSNGLMM producing smaller absolute bias in some cases and the BNGLMM performing better in others. Overall, both methods provided relatively accurate estimates of pooled sensitivity and specificity, particularly when the number of studies was moderate or large, with no consistent advantage of either method in terms of empirical bias. Similar patterns emerged across the additional simulation scenarios in the Ancillary Files: the relative performance of the two methods varied across settings, but empirical biases generally decreased in magnitude as the number of studies increased.

Figure~\ref{fig:rmse_SeSp} presents the RMSE of the estimated pooled sensitivity and pooled specificity for the BGLMM and the proposed BSNGLMM. Under symmetric random effects (\(\alpha_1=\alpha_2=0\)), the two methods exhibited nearly identical RMSE, with their curves almost completely overlapping across all combinations of true sensitivity and specificity. Similarly, under negative and positive skewness, the RMSE curves for both methods were nearly indistinguishable, with substantial overlap across the two skewness settings. However, RMSE under symmetric random effects was consistently higher than under negative and positive skewness for both methods. Regardless of the skewness setting, RMSE decreased substantially as the number of studies increased, with the largest reductions occurring between 10 and 40 studies. Overall, these findings indicate that the BGLMM and BSNGLMM achieve comparable estimation accuracy for pooled sensitivity and specificity across the considered skewness settings, with no consistent RMSE advantage for either method. Similar patterns appeared in the additional simulation scenarios in the Ancillary Files.

Figure~\ref{fig:cp_SeSp} presents the empirical CPs of the nominal 95\% CIs for pooled sensitivity and pooled specificity obtained using the BGLMM and the proposed BSNGLMM. Under symmetric random effects (\(\alpha_1=\alpha_2=0\)), both methods exhibited coverage probabilities below the nominal level when the number of studies was small, particularly at \(K=10\), with coverage generally improving as the number of studies increased. Under negative and positive skewness, the two methods showed broadly comparable coverage probabilities, although their relative performance varied across combinations of true sensitivity and specificity and numbers of studies. Neither method consistently achieved coverage probabilities closer to the nominal 95\% level under asymmetric random effects. Overall, coverage probabilities for both methods approached the nominal level as the number of studies increased, indicating improved confidence interval performance in larger meta-analyses, with no systematic coverage advantage or deterioration associated with the proposed BSNGLMM.

Figure~\ref{fig:ciwidth_SeSp} presents the mean widths of the nominal 95\% CIs for pooled sensitivity and pooled specificity obtained using the BGLMM and the proposed BSNGLMM. Under symmetric random effects (\(\alpha_1=\alpha_2=0\)), the two methods produced nearly identical CI widths across the combinations of true sensitivity and specificity. Similarly, under negative and positive skewness, the CI widths for both methods were highly comparable, with their curves almost completely overlapping within each skewness setting. However, the intervals under symmetric random effects were generally wider than those under negative and positive skewness, particularly for pooled specificity. For both methods, the mean CI widths decreased substantially as the number of studies increased, with the largest reductions occurring between 10 and 40 studies. In addition, CIs tended to be narrower at higher values of true sensitivity and specificity. Overall, these findings indicate that the proposed BSNGLMM achieves interval widths comparable to those of the conventional BGLMM across the considered skewness settings, while allowing for asymmetric between-study heterogeneity. Similar patterns were observed across the additional simulation scenarios presented in the Ancillary Files.

Figure~\ref{fig:bias_variance} presents the empirical bias of the estimated between-study variance components, $\sigma_1^2$ and $\sigma_2^2$, for the BGLMM and the proposed BSNGLMM. Overall, both methods tended to underestimate the between-study variances across the considered combinations of true sensitivity and specificity, although the magnitude of underestimation varied by model and skewness setting. Under symmetric random effects ($\alpha_1=\alpha_2=0$), the two methods exhibited comparable empirical biases, as expected, because the BSNGLMM reduces to the conventional BGLMM when the skewness parameters are zero. For both methods, the empirical biases generally approached zero as the number of studies increased. In contrast, under negative and positive skewness, the BSNGLMM consistently produced substantially lower absolute biases than the conventional BGLMM. This improvement was particularly pronounced for $\sigma_2^2$, where the BGLMM exhibited persistent negative bias even as the number of studies increased, whereas the BSNGLMM biases approached zero. A similar pattern emerged for $\sigma_1^2$, although the bias magnitude was lower. These findings suggest that explicitly accommodating asymmetric between-study random effects improves variance-component estimation accuracy, while the conventional BGLMM may substantially underestimate between-study heterogeneity when the underlying random-effects distribution is skewed. Similar patterns were observed across the additional simulation scenarios presented in the Ancillary Files, confirming the consistently lower absolute bias of the BSNGLMM in estimating between-study variance components under asymmetric random effects.

Figure~\ref{fig:rmse_variance} presents the RMSE of the estimated between-study variance components, $\sigma_1^2$ and $\sigma_2^2$, for the BGLMM and the proposed BSNGLMM. Under symmetric random effects ($\alpha_1=\alpha_2=0$), the two methods exhibited comparable RMSE across the considered combinations of true sensitivity and specificity, as expected because the BSNGLMM reduces to the standard BGLMM in the absence of skewness. In contrast, under negative and positive skewness, the BSNGLMM consistently achieved lower RMSE than the BGLMM for both variance components, with the improvement being particularly pronounced for $\sigma_2^2$. Although RMSE generally decreased as the number of studies increased for both methods, the differences under asymmetric random effects remained substantial, particularly for $\sigma_2^2$, where the conventional BGLMM exhibited persistently higher RMSE even with 80 studies. Overall, these findings indicate that explicitly accommodating asymmetric between-study random effects improves variance-component estimation accuracy under skewness while maintaining performance comparable to the conventional BGLMM under symmetry. Similar patterns appeared across the additional simulation scenarios in the Ancillary Files.

Figure~\ref{fig:bias_rmse_covariance} presents the empirical bias and RMSE of the estimated between-study covariance parameter, $\sigma_{12}$, for the BGLMM and the proposed BSNGLMM. Under symmetric random effects ($\alpha_1=\alpha_2=0$), both methods exhibited negligible empirical bias and nearly identical RMSE across the considered combinations of true sensitivity and specificity, indicating no systematic overestimation or underestimation of the covariance parameter. In contrast, under negative and positive skewness, both methods generally underestimated the covariance parameter, although the conventional BGLMM showed substantially greater underestimation. In particular, the BGLMM exhibited persistent negative bias, with little improvement as the number of studies increased, whereas the BSNGLMM produced substantially smaller negative biases that generally approached zero. Consistent with these bias patterns, the BSNGLMM achieved substantially lower RMSE under asymmetric random effects, with the differences remaining evident even at $K=80$. Overall, these findings indicate that explicitly accommodating asymmetric between-study random effects reduces the systematic underestimation of the covariance parameter and improves its estimation accuracy, while maintaining performance comparable to the conventional BGLMM under symmetry.

Overall, the simulation results indicate that the proposed BSNGLMM provides estimation performance comparable to the standard BGLMM for estimating pooled sensitivity and pooled specificity, with similar empirical bias, RMSE, CPs, and CI widths across the considered simulation settings. Under symmetric random effects, the two models also exhibited comparable performance in estimating the between-study variance–covariance components. However, under asymmetric random effects, the BSNGLMM consistently achieved substantially lower absolute bias and RMSE for the variance–covariance parameters, whereas the conventional BGLMM tended to underestimate between-study heterogeneity. These findings highlight the principal advantage of the proposed BSNGLMM: improved estimation of between-study heterogeneity under skewness without compromising the estimation of pooled diagnostic accuracy measures.

\section{Real data application}\label{S5}

We evaluated the practical performance of the proposed BSNGLMM
relative to the conventional BGLMM using the two datasets
described in Section \ref{S2}. For the hepatocellular carcinoma dataset, the BGLMM and BSNGLMM produced very similar estimates of pooled sensitivity and specificity (Table~\ref{tab:HCCProject2}). The pooled sensitivity was estimated as 59.82\% (95\% CI: 57.94\%--61.68\%) under the BGLMM and 59.81\% (95\% CI: 57.90\%--61.69\%) under the BSNGLMM. Similarly, the pooled specificity estimates were 84.73\% (95\% CI: 82.71\%--86.55\%) and 84.39\% (95\% CI: 82.35\%--86.24\%), respectively. The CIs overlapped substantially and had nearly identical widths under both models, indicating comparable uncertainty in the estimated pooled diagnostic accuracy measures. The estimated between-study variance--covariance parameters were also very similar between the two models. In particular, the estimated variances were 0.17 and 0.73 under the BGLMM compared with 0.18 and 0.73 under the BSNGLMM, while the corresponding covariance estimates were both approximately $-0.10$. Thus, for this dataset, the two models provided very similar characterizations of between-study heterogeneity. Together with the nearly identical pooled sensitivity and specificity estimates and their associated CIs, these results indicate that allowing for skewness had little practical impact on the principal diagnostic accuracy and heterogeneity estimates for the hepatocellular carcinoma dataset.

Regarding model comparison, the BGLMM yielded a slightly lower Akaike information criterion (AIC = 51,375.46) than the proposed BSNGLMM (AIC = 51,377.38), with a difference of only 1.92, indicating a marginal preference for the simpler model. Furthermore, the bootstrap LRT did not provide evidence of improved model fit when allowing for asymmetric between-study random effects ($p_{\mathrm{boot}}=0.67$). Taken together, these results suggest that the additional flexibility introduced by the BSNGLMM is not warranted for the hepatocellular carcinoma dataset, as the conventional BGLMM provides an adequate and more parsimonious representation of the observed data.

\begin{table}[H]
\centering
\caption{Estimates of the pooled sensitivity (Se), specificity (Sp), and
between-study heterogeneity parameters, together with model comparison
statistics, for the hepatocellular carcinoma dataset from
\citet{colli2021abdominal}.}
\label{tab:HCCProject2}

\begin{tabular}{lcc}
\toprule
& \multicolumn{2}{c}{\textbf{Model}} \\
\cmidrule(lr){2-3}
\textbf{Parameter} & \textbf{BGLMM} & \textbf{BSNGLMM} \\
\midrule
Se (95\% CI) & 59.82 (57.94, 61.68) & 59.81 (57.90, 61.69) \\
Sp (95\% CI) & 84.73 (82.71, 86.55) & 84.39 (82.35, 86.24) \\
$\sigma_1^2$ & 0.17 & 0.18 \\
$\sigma_2^2$ & 0.73 & 0.73 \\
$\sigma_{12}$ & -0.10 & -0.10 \\
$\hat{\alpha}_1, \hat{\alpha}_2$ & --- & -1.23, 0.81 \\
\midrule
AIC & 51,375.46 & 51,377.38 \\
LRT ($p_{\mathrm{boot}}$) & --- & 2.07 (0.67) \\
\bottomrule
\end{tabular}
\vspace{2mm}
\begin{minipage}{0.95\textwidth}
\footnotesize
$p_{\mathrm{boot}}$ denotes a p-value obtained from 1,000 bootstrap samples.
\end{minipage}
\end{table}

For the semi-synthetic point-of-care HIV viral-load IPD, the BGLMM and BSNGLMM yielded broadly comparable estimates of diagnostic accuracy (Table~\ref{tab:PVLProject2_1}). The estimated sensitivity was 95.55\% (95\% CI: 93.03\%--97.19\%) under the BGLMM and 95.65\% (95\% CI: 93.16\%--97.26\%) under the BSNGLMM. The corresponding specificity estimates were 96.24\% (95\% CI: 92.67\%--98.10\%) and 95.14\% (95\% CI: 91.50\%--97.27\%), respectively. The CIs for sensitivity overlapped substantially and were comparable in width, whereas the BSNGLMM yielded a slightly wider interval for specificity, suggesting greater uncertainty in the conditional specificity estimate. The estimated participant-level age and sex effects were nearly identical across the two models, with all corresponding 95\% CIs for the odds ratios including unity. Although these covariates were synthetically generated and therefore do not support clinical interpretation, their inclusion demonstrates the proposed BSNGLMM's ability to accommodate participant-level covariates. Overall, allowing for asymmetric between-study random effects had little impact on the estimated diagnostic accuracy and covariate effects, despite differences in the estimated heterogeneity structure.

\begin{table}[H]
\centering
\caption{Estimates of sensitivity (Se), specificity (Sp),
participant-level covariate effects, and between-study
heterogeneity parameters, together with model comparison
statistics, for the semi-synthetic point-of-care viral
load IPD dataset based on \citet{Ochodo2022}.}
\label{tab:PVLProject2_1}
\begin{tabular}{lcc}
\toprule
& \multicolumn{2}{c}{\textbf{Model}} \\
\cmidrule(lr){2-3}
\textbf{Parameter}
& \textbf{BGLMM}
& \textbf{BSNGLMM} \\
\midrule
\multicolumn{3}{l}{\textit{Diagnostic accuracy (95\% CI)}} \\
Se (\%)
& 95.55 (93.03, 97.19)
& 95.65 (93.16, 97.26) \\
Sp (\%)
& 96.24 (92.67, 98.10)
& 95.14 (91.50, 97.27) \\
\addlinespace[3pt]

\multicolumn{3}{l}{\textit{Covariate effects: OR (95\% CI)}} \\
Age, diseased
& 1.11 (0.99, 1.24)
& 1.11 (0.99, 1.24) \\
Age, non-diseased
& 0.98 (0.89, 1.09)
& 0.98 (0.89, 1.09) \\
Sex, diseased
& 1.18 (0.92, 1.52)
& 1.18 (0.92, 1.52) \\
Sex, non-diseased
& 1.06 (0.84, 1.33)
& 1.06 (0.84, 1.33) \\
\addlinespace[3pt]

\multicolumn{3}{l}{\textit{Between-study random effects}} \\
$\sigma_1^2$
& 0.97 & 0.93 \\
$\sigma_2^2$
& 2.70 & 1.76 \\
$\sigma_{12}$
& -0.84 & -0.65 \\
$\hat{\alpha}_1,\hat{\alpha}_2$
& --- & -1.17, -9.98 \\
\midrule

\multicolumn{3}{l}{\textit{Model comparison}} \\
AIC
& 4112.24 & 4108.65 \\
LRT ($p_{\mathrm{boot}}$)
& --- & 7.590 (0.043) \\
\bottomrule
\end{tabular}

\vspace{2mm}
\begin{minipage}{0.95\textwidth}
\footnotesize
OR = odds ratio; $p_{\mathrm{boot}}$ denotes a p-value obtained from 1,000 bootstrap samples.
\end{minipage}
\end{table}

We observed more noticeable differences between the models in the estimated between-study heterogeneity parameters. While the estimated variance for logit-sensitivity was similar between the BGLMM and BSNGLMM (0.95 versus 0.93), the estimated variance for logit-specificity decreased from 2.71 under the BGLMM to 1.76 under the BSNGLMM. Similarly, the estimated covariance increased from $-0.84$ under the BGLMM to $-0.65$ under the BSNGLMM, indicating a smaller magnitude of negative covariance. The estimated skewness parameters were $\hat{\alpha}_1=-1.16$ and $\hat{\alpha}2=-9.98$, suggesting departures from symmetry in the fitted random-effects distribution, particularly along the specificity dimension. Regarding model comparison, the BSNGLMM yielded a lower AIC (41,08.65) than the conventional BGLMM (41,12.24), corresponding to a difference of 3.59 in favour of the BSNGLMM. Furthermore, the bootstrap LRT provided evidence of improved model fit when allowing for asymmetric random effects ($p_{\mathrm{boot}}= 0.043$). Together, these findings indicate that accommodating skewness improves model fit and substantially changes the characterization of between-study heterogeneity for the point-of-care viral load dataset.

Overall, the two applications illustrate complementary features of the proposed methodology. For the hepatocellular carcinoma dataset, the BGLMM and BSNGLMM yielded nearly identical estimates of pooled diagnostic accuracy, CIs, and between-study variance--covariance parameters, with model comparison providing no compelling evidence that allowing for skewness improved model fit. In contrast, for the semi-synthetic point-of-care HIV viral-load IPD dataset, the BSNGLMM yielded broadly comparable sensitivity and specificity estimates but different estimates of between-study heterogeneity, particularly for the logit-specificity variance and covariance parameters. The lower AIC and statistically significant parametric-bootstrap LRT provided further evidence favouring the BSNGLMM for this application. Taken together, these findings suggest that the proposed BSNGLMM provides a flexible extension of the conventional BGLMM, allowing for asymmetric between-study random-effects distributions when supported by the data, while yielding comparable diagnostic accuracy estimates when the additional flexibility is not warranted.

\section{Discussion}\label{S6}

In this paper, we developed a bivariate skew-normal generalized linear mixed model (BSNGLMM) for one-stage individual participant data meta-analysis (IPDMA) of diagnostic test accuracy (DTA) studies to address the restrictive assumption of bivariate normally distributed random effects in conventional hierarchical models. The proposed model extends the conventional bivariate normal generalized linear mixed model (BGLMM) by replacing the bivariate normal random-effects distribution with a centred bivariate skew-normal distribution, thereby accommodating asymmetric between-study heterogeneity while retaining the population-average interpretation of the pooled sensitivity, pooled specificity, and the between-study variance-covariance parameters. To the best of our knowledge, this is the first likelihood-based one-stage IPD framework for DTA meta-analysis that explicitly accommodates skew-normal random effects.

Overall, the proposed BSNGLMM produced pooled sensitivity and specificity estimates comparable to those of the conventional BGLMM in terms of empirical bias, RMSE, coverage probability, and CI width. These findings are consistent with \citet{lee2008flexible} and \citet{neuhaus1992effects}, who reported that adopting more flexible random-effects distributions has little influence on fixed-effect parameter estimates. In contrast, the proposed BSNGLMM consistently provided more accurate estimation of the between-study variance-covariance parameters, yielding smaller empirical bias and RMSE across the simulated skewness settings. These findings are also consistent with \citet{turner2001bayesian}, \citet{pinheiro2001efficient}, and \citet{fernandez1998bayesian}, who showed that variance-component estimation is considerably more sensitive to misspecification of the random-effects distribution than fixed-effects estimation. Collectively, these results indicate that explicitly modelling asymmetric random effects improves estimation of between-study heterogeneity while preserving reliable estimation of the primary diagnostic accuracy measures.

These findings also provide practical guidance for applied researchers. In
practice, the proposed BSNGLMM is particularly useful when graphical
diagnostics or formal tests suggest departures from multivariate normality, or
when accurate estimation of the between-study variance-covariance structure is
an important objective. Because the proposed model reduces to the conventional
BGLMM when the skewness parameters are zero, investigators can adopt the
BSNGLMM as a flexible extension of the conventional model without sacrificing
its familiar interpretation under approximate normality.

Although estimation of pooled sensitivity and pooled specificity remains a primary objective of DTA meta-analysis, accurate estimation of the between-study variance--covariance structure is also important for characterizing heterogeneity and interpreting diagnostic performance across studies \cite{reitsma2005bivariate, macaskill2023understanding}. In particular, the between-study variance components quantify variation in sensitivity and specificity, while the covariance parameter characterizes their association across studies \cite{reitsma2005bivariate}. Reliable estimation of these parameters is important for constructing prediction regions that describe the expected variability in diagnostic accuracy across future studies or clinical settings \cite{riley2011interpretation, macaskill2023understanding}. Furthermore, hierarchical meta-regression models allow investigators to examine potential sources of heterogeneity by incorporating study-level and, within an IPD framework, participant-level covariates \cite{reitsma2005bivariate, macaskill2023understanding}. These considerations highlight the importance of characterizing between-study heterogeneity when assessing the applicability of pooled diagnostic accuracy estimates to different populations and healthcare settings. Consequently, the improved estimation of variance--covariance parameters observed for the proposed BSNGLMM under asymmetric random effects may contribute to more reliable heterogeneity characterization and provide a stronger basis for subsequent predictive analyses.

These findings naturally extend the growing body of research on flexible random-effects models for DTA meta-analysis. The hierarchical models of \citet{reitsma2005bivariate}, \citet{chu2006bivariate}, and \citet{hamza2008binomial} assume that the study-specific random effects follow a bivariate normal distribution and have become the standard methods for synthesizing DTA studies. Nevertheless, assuming symmetric random effects may not adequately represent the asymmetric heterogeneity arising from differences in patient characteristics, disease spectrum, diagnostic thresholds, laboratory procedures, reference standards, and study quality. Alternative modelling strategies based on heavy-tailed distributions, copulas, beta-binomial models, and robust random-effects distributions have therefore been proposed to relax this assumption \cite{verbeke1996linear, pinheiro2001efficient, lee2008flexible, hamza2008binomial, nikoloulopoulos2015mixed, kuss2014meta, negeri2020robust}. More recently, \citet{negeri2020skew} proposed a skew-normal random-effects model for aggregate-data DTA meta-analysis. The proposed BSNGLMM extends this line of research from aggregate-data meta-analysis to the one-stage IPD framework, allowing participant-level covariates to be incorporated directly within a unified likelihood-based hierarchical model while simultaneously accommodating asymmetric between-study heterogeneity.

An important feature of the proposed BSNGLMM is that it reduces to the conventional BGLMM when the shape parameters are equal to zero. Consequently, the proposed model should be viewed as a flexible generalization rather than a replacement of the conventional BGLMM. This nesting property allows investigators to assess whether accommodating asymmetric random effects improves model fit by comparing information criteria, such as the AIC, and conducting a parametric bootstrap LRT. In particular, a lower AIC for the BSNGLMM and a statistically significant bootstrap LRT provide evidence in favour of accommodating asymmetry in the between-study random-effects distribution. Thus, the proposed framework enables data-driven model comparison while preserving the familiar interpretation of the pooled sensitivity, pooled specificity, and between-study variance--covariance parameters.

The semi-synthetic HIV viral-load IPD application further illustrates the practical relevance of the proposed methodology. Formal assessments of bivariate normality, together with graphical diagnostics, suggested departures from the conventional normal random-effects assumption, particularly in the specificity component. Furthermore, the lower AIC and statistically significant parametric-bootstrap LRT provided evidence favouring the BSNGLMM over the conventional BGLMM. These findings suggest that accommodating asymmetric between-study random effects may improve model fit when the conventional bivariate normality assumption is inadequate, while retaining the familiar hierarchical modelling framework and allowing for participant-level covariates.

Several limitations should be acknowledged. First, the proposed methodology assumes a bivariate skew-normal distribution for the random effects and therefore does not explicitly accommodate heavy-tailed or multimodal heterogeneity. Second, parameter estimation uses Template Model Builder (TMB), with the study-specific random effects integrated out via a Laplace approximation and uncertainty quantified using automatic differentiation and the corresponding information matrix. Although this framework provides a computationally efficient approach to fitting the proposed model, estimation is more complex than under the conventional BGLMM because of the additional skewness parameters and the more flexible random-effects distribution. In addition, estimation of the skewness parameters may be challenging when the number of studies is small, as limited information is available to characterize departures from symmetry in the between-study random-effects distribution. Finally, the current methodology has been developed for binary diagnostic tests evaluated at a common threshold and therefore does not directly accommodate multiple thresholds, imperfect reference standards, or missing participant-level outcomes.

Future research may extend the proposed framework by considering more flexible random-effects distributions, such as the bivariate skew-$t$ distribution, which accommodates asymmetry and heavy tails, or bivariate finite mixture random-effects distributions to identify and accommodate potentially outlying studies, as proposed by \citet{negeri2025bivariate} in the aggregate-data DTA meta-analysis setting. Extending these approaches to one-stage IPDMA could provide additional flexibility for modelling complex between-study heterogeneity and reducing the influence of outlying studies. Bayesian implementations may offer further flexibility for estimation and uncertainty quantification in complex hierarchical models. Other promising directions include extending the methodology to multiple-threshold diagnostic tests, imperfect reference standards, multivariate diagnostic outcomes, network meta-analysis of DTA studies, verification bias, and missing participant-level data.

In conclusion, we have developed the first likelihood-based BSNGLMM for one-stage IPDMA of DTA studies. The proposed methodology preserves the desirable inferential properties of the conventional BGLMM for estimating pooled sensitivity and pooled specificity while providing more accurate estimation of the between-study variance-covariance structure through a flexible skew-normal random-effects distribution. As IPD become increasingly available through collaborative research and data-sharing initiatives, the proposed BSNGLMM offers a principled, practical, and flexible extension of existing hierarchical models for diagnostic evidence synthesis. Its principal contribution is to provide a more flexible characterization of asymmetric between-study heterogeneity in one-stage IPDMA of DTA studies while preserving estimation of the primary diagnostic accuracy measures.

\paragraph{Acknowledgments.}
The authors are grateful for the computing facilities provided by the Faculty of Mathematics at the University of Waterloo.

\paragraph{Funding Statement.}
ZFN would like to acknowledge funding from the Natural Sciences and Engineering Research Council of Canada (NSERC), grant number RGPIN-2024-04652.

\appendix
\section{Derivation of the First Two Moments of the Multivariate Skew-Normal Distribution}
\label{app:skewnormal_moments}

Let
$
\mathbf{U}
\sim
SN_p(\boldsymbol{\xi},\boldsymbol{\Omega},\boldsymbol{\alpha}),
$
where $\boldsymbol{\xi}\in\mathbb{R}^p$ is a location vector,
$\boldsymbol{\Omega}$ is a positive-definite scale matrix, and
$\boldsymbol{\alpha}\in\mathbb{R}^p$ is a shape vector. We use the
direct parameterization of the multivariate skew-normal distribution
implemented in the \texttt{sn} package.

Let
$
\boldsymbol{\omega}
=
\operatorname{diag}
\left(
\sqrt{\Omega_{11}},\ldots,\sqrt{\Omega_{pp}}
\right),
$
and define the corresponding correlation matrix as
$
\bar{\boldsymbol{\Omega}}
=
\boldsymbol{\omega}^{-1}
\boldsymbol{\Omega}
\boldsymbol{\omega}^{-1}.
$
The standardized skewness vector is
$
\bar{\boldsymbol{\delta}}
=
\frac{
\bar{\boldsymbol{\Omega}}\boldsymbol{\alpha}
}{
\sqrt{
1+
\boldsymbol{\alpha}^{\top}
\bar{\boldsymbol{\Omega}}
\boldsymbol{\alpha}
}
},
$
and the corresponding vector on the original scale is
$
\boldsymbol{\delta}
=
\boldsymbol{\omega}\bar{\boldsymbol{\delta}}.
$

Under this parameterization, the moment generating function of
$\mathbf{U}$ is
$
M_{\mathbf{U}}(\mathbf{t})
=
2
\exp\left(
\boldsymbol{\xi}^{\top}\mathbf{t}
+
\frac{1}{2}
\mathbf{t}^{\top}
\boldsymbol{\Omega}
\mathbf{t}
\right)
\Phi\left(
\boldsymbol{\delta}^{\top}\mathbf{t}
\right),
$
where $\Phi(\cdot)$ denotes the standard normal distribution function.
The corresponding cumulant generating function is
$
K_{\mathbf{U}}(\mathbf{t})
=
\log M_{\mathbf{U}}(\mathbf{t})
=
\log 2
+
\boldsymbol{\xi}^{\top}\mathbf{t}
+
\frac{1}{2}
\mathbf{t}^{\top}
\boldsymbol{\Omega}
\mathbf{t}
+
\log\Phi(\boldsymbol{\delta}^{\top}\mathbf{t}).
$

The mean vector is obtained by differentiating the cumulant generating
function with respect to $\mathbf{t}$ and evaluating at
$\mathbf{t}=\mathbf{0}$:
$
E(\mathbf{U})
=
\nabla_{\mathbf{t}}
K_{\mathbf{U}}(\mathbf{t})
\bigg|_{\mathbf{t}=\mathbf{0}}.
$
Since
$
\nabla_{\mathbf{t}}
K_{\mathbf{U}}(\mathbf{t})
=
\boldsymbol{\xi}
+
\boldsymbol{\Omega}\mathbf{t}
+
\frac{
\phi(\boldsymbol{\delta}^{\top}\mathbf{t})
}{
\Phi(\boldsymbol{\delta}^{\top}\mathbf{t})
}
\boldsymbol{\delta},
$
where $\phi(\cdot)$ denotes the standard normal density, evaluating at
$\mathbf{t}=\mathbf{0}$ and using
$\phi(0)=1/\sqrt{2\pi}$ and $\Phi(0)=1/2$ gives
$
E(\mathbf{U})
=
\boldsymbol{\xi}
+
\sqrt{\frac{2}{\pi}}
\boldsymbol{\delta}.
$

The covariance matrix is obtained from the Hessian of the cumulant
generating function:
$
\mathrm{Var}(\mathbf{U})
=
\nabla_{\mathbf{t}}^2
K_{\mathbf{U}}(\mathbf{t})
\bigg|_{\mathbf{t}=\mathbf{0}}.
$
The contribution from the quadratic term is
$
\nabla_{\mathbf{t}}^2
\left(
\frac{1}{2}
\mathbf{t}^{\top}
\boldsymbol{\Omega}
\mathbf{t}
\right)
=
\boldsymbol{\Omega}.
$
For the remaining term, let
$
z=\boldsymbol{\delta}^{\top}\mathbf{t}
$
and
$
r(z)=\frac{\phi(z)}{\Phi(z)}.
$
Then
$
\nabla_{\mathbf{t}}
\log\Phi(\boldsymbol{\delta}^{\top}\mathbf{t})
=
r(z)\boldsymbol{\delta},
$
and
$
\nabla_{\mathbf{t}}^2
\log\Phi(\boldsymbol{\delta}^{\top}\mathbf{t})
=
r'(z)
\boldsymbol{\delta}
\boldsymbol{\delta}^{\top}.
$
Since
$
r'(z)
=
-r(z)\{z+r(z)\},
$
we have
$
r(0)=\sqrt{\frac{2}{\pi}}
$
and
$
r'(0)=-\frac{2}{\pi}.
$
Therefore,
$
\nabla_{\mathbf{t}}^2
\log\Phi(\boldsymbol{\delta}^{\top}\mathbf{t})
\bigg|_{\mathbf{t}=\mathbf{0}}
=
-\frac{2}{\pi}
\boldsymbol{\delta}
\boldsymbol{\delta}^{\top}.
$
It follows that
$
\mathrm{Var}(\mathbf{U})
=
\boldsymbol{\Omega}
-
\frac{2}{\pi}
\boldsymbol{\delta}
\boldsymbol{\delta}^{\top}.
$

Thus, the first two moments of the multivariate skew-normal distribution
under the direct parameterization are
$
E(\mathbf{U})
=
\boldsymbol{\xi}
+
\sqrt{\frac{2}{\pi}}
\boldsymbol{\delta},
$
and
$
\mathrm{Var}(\mathbf{U})
=
\boldsymbol{\Omega}
-
\frac{2}{\pi}
\boldsymbol{\delta}
\boldsymbol{\delta}^{\top},
$
where
$
\boldsymbol{\delta}
=
\boldsymbol{\omega}
\bar{\boldsymbol{\delta}}
$
and
$
\bar{\boldsymbol{\delta}}
=
\frac{
\bar{\boldsymbol{\Omega}}\boldsymbol{\alpha}
}{
\sqrt{
1+
\boldsymbol{\alpha}^{\top}
\bar{\boldsymbol{\Omega}}
\boldsymbol{\alpha}
}
}.
$

To obtain centred random effects in the proposed BSNGLMM, we impose
$
E(\mathbf{U})=\mathbf{0}.
$
Using the expression for the mean, this constraint implies
$
\boldsymbol{\xi}
+
\sqrt{\frac{2}{\pi}}
\boldsymbol{\delta}
=
\mathbf{0},
$
and hence
$
\boldsymbol{\xi}
=
-\sqrt{\frac{2}{\pi}}
\boldsymbol{\delta}.
$

Under this centred parameterization,
$
\mathbf{U}
\sim
SN_p
\left(
-\sqrt{\frac{2}{\pi}}\boldsymbol{\delta},
\boldsymbol{\Omega},
\boldsymbol{\alpha}
\right),
$
so that
$
E(\mathbf{U})=\mathbf{0}.
$
The covariance matrix of the centred random effects is
$
\boldsymbol{\Sigma}
=
\mathrm{Var}(\mathbf{U})
=
\boldsymbol{\Omega}
-
\frac{2}{\pi}
\boldsymbol{\delta}
\boldsymbol{\delta}^{\top}.
$
Equivalently,
$
\boldsymbol{\Omega}
=
\boldsymbol{\Sigma}
+
\frac{2}{\pi}
\boldsymbol{\delta}
\boldsymbol{\delta}^{\top}.
$

When $\boldsymbol{\alpha}=\mathbf{0}$, it follows that
$
\bar{\boldsymbol{\delta}}=\mathbf{0},
\qquad
\boldsymbol{\delta}=\mathbf{0},
\qquad
\boldsymbol{\xi}=\mathbf{0},
$
and therefore
$
\boldsymbol{\Omega}=\boldsymbol{\Sigma}.
$
Consequently, the centred multivariate skew-normal distribution reduces
to the multivariate normal distribution:
$
SN_p(\mathbf{0},\boldsymbol{\Sigma},\mathbf{0})
=
N_p(\mathbf{0},\boldsymbol{\Sigma}).
$

Higher-order moments and cumulants can be obtained by successive
differentiation of the cumulant generating function. However, the first two moments are sufficient to establish the centring constraint and covariance structure of the proposed random effects. Therefore, higher-order moment expressions are omitted.

\newpage 
\bibliographystyle{unsrtnat}
\bibliography{References}  






\end{document}